\documentclass[a4paper]{cas-dc} 
\usepackage[numbers, sort&compress]{natbib}
\usepackage{amssymb}
\usepackage{amsmath}
\usepackage{hyperref}
\usepackage{caption}
\usepackage{subcaption}
\usepackage{xcolor}
\usepackage{lipsum}
\usepackage[normalem]{ulem} 
\usepackage{hyphenat}
\usepackage{enumitem}
\usepackage{diagbox}
\usepackage{minted}
\usepackage[T1]{fontenc}
\usepackage[utf8]{inputenc}
\usepackage{booktabs}
\usepackage{graphicx}
\usepackage[section]{placeins}
\newcommand{\Hself}{$H_{\mathrm{self}}$}
\newcommand{\Hpeer}{$H_{\mathrm{peer}}$}
\newcommand{\Hfund}{$H_{\mathrm{fund}}$}
\newcommand{\Hbudget}{$H_{\mathrm{budget}}$}
\newcommand{\NOx}{NO\textsubscript{2}}

\def\tsc#1{\csdef{#1}{\textsc{\lowercase{#1}}\xspace}}
\tsc{WGM}
\tsc{QE}
\tsc{EP}
\tsc{PMS}
\tsc{BEC}
\tsc{DE}

\begin{document}
\let\WriteBookmarks\relax
\def\floatpagepagefraction{1}
\def\textpagefraction{.001}

\shorttitle{Unequal exposure to air pollution shapes distinct cooperative regimes}

\shortauthors{Marc Sadurní et~al.}  

\title[mode=title]{Unequal exposure to air pollution shapes distinct cooperative regimes: Evidence from an urban citizen science collective-risk experiment}

\author[1,2]{Marc Sadurní}[
    orcid=0000-0002-9870-5513]
    \cormark[1]
\ead{marc.sadurni@ub.edu}

\affiliation[1]{organization={Departament de Física de la Matèria Condensada, Universitat de Barcelona},
            addressline={Martí i Franquès, 1}, 
            city={Barcelona},
            postcode={08028}, 
            state={Catalonia},
            country={Spain}}
            
\affiliation[2]{organization={Universitat de Barcelona Institute of Complex Systems (UBICS)}, 
            city={Barcelona}, 
            state={Catalonia},
            country={Spain}}

\affiliation[3]{organization={Big Data and Data Science Unit, Eurecat, Centre Tecnològic de Catalunya, Barcelona}, city={Barcelona}, postcode={08005}, state={Catalonia}, country={Spain}}
            
\affiliation[4]{organization={Serra H\'unter Fellow, Generalitat de Catalunya},
            state={Catalonia},
            country={Spain}}

\author[1,2]{Martín F. Díaz}[
    orcid=0009-0009-3682-4814]
\ead{mf.diaz@ub.edu}

\author[1,3]{Juli\'an Vicens}[
    orcid=0000-0003-0643-0469]
\ead{julian.vicens@eurecat.org}

\author[1,2,4]{Miquel Montero}[
    orcid=0000-0002-3221-1211]
    \cormark[1]
\ead{miquel.montero@ub.edu}

\author[1,2]{Josep Perelló}[
    orcid=0000-0001-8533-6539]
    \cormark[1]
\ead{josep.perello@ub.edu}
\cortext[1]{Corresponding authors}

\begin{abstract}
Climate-neutral urban transitions require residents with unequal resources to contribute towards shared environmental goals. While previous research has focused on the magnitude of inequality, less is understood about how the distribution of environmental disadvantage shapes collective action. We explore this question through a citizen science collective-risk experiment conducted in public spaces across Barcelona engaging 462 residents. Endowments reflected district-level differences in nitrogen dioxide exposure and generated three conditions: equal endowments, a minority disadvantaged distribution, and a majority disadvantaged distribution. Collective targets were achieved in 96.1\% of games, yet success carried markedly different social costs. Majority disadvantaged groups ended with substantially higher inequality than minority disadvantaged groups. These patterns indicate that alternative distributions of environmental disadvantage generate distinct cooperative regimes rather than different intensities of the same behaviour. To investigate the underlying mechanisms, we develop the Empirical Heuristic-Ensemble method, a data-driven agent-based approach calibrated from observed decisions. The framework reproduces the principal cooperative structures observed and reveals distinct combinations of behavioural drivers. We also examine how collective outcomes respond when vulnerability changes faster than behavioural patterns. Collective success is substantially more sensitive to compositional changes when behavioural responses are calibrated under widespread disadvantage. Taken together, these findings indicate that urban environmental transitions involve more than reducing pollution levels. They also redistribute environmental advantages and disadvantages across populations, thereby reshaping the conditions under which collective action takes place. Understanding how environmental disadvantage is distributed and how collective responses emerge is central to human-centred approaches to urban resilience, collective action, and environmental governance.
\end{abstract}




\maketitle

\section{Introduction}
\label{sec:intro}

Cities are at the forefront of climate change mitigation and adaptation challenges \citep{corfee2009,bulkeley2013cities,Mi2019}. They concentrate populations, economic activity, environmental risks, and greenhouse-gas emissions, but they also constitute key arenas for experimentation, governance, and collective action in the transition towards urban sustainability. This is the premise of the European Union's Cities Mission, which tasks a first wave of cities with reaching climate neutrality by 2030 \citep{eumission2022} and casts them as experimentation hubs whose transitions depend on engaging residents as active participants rather than passive subjects \citep{bulkeley2013experiment,voytenko2016}. Such transitions are rarely experienced under equal conditions. Residents differ in their exposure to environmental risks, their vulnerability to environmental hazards, and their capacity to contribute to collective responses \citep{schlosberg2013,shi2016,Moreno2016,Anguelovski2023}. Understanding how cooperation emerges under these unequal conditions is therefore becoming a central question for human-centred approaches to urban resilience and governance \citep{Bulkeley2013,Anguelovski2014,Boyd2015,Meerow2016,Zografos2020,Satorras2020,Myna2024,Mukiga2025,Borowska2026,Jang2026}. 

Clean air provides a paradigmatic case of these challenges, as air pollution remains one of the most pressing environmental threats in European cities \citep{wang2016,Rodrigues2021,EEA2026}. Nitrogen dioxide (\NOx) concentrations frequently exceed health-based recommendations, generating respiratory and cardiovascular morbidity, reduced well-being, and long-term health inequalities, particularly among vulnerable populations \citep{who2018}. Cities increasingly rely on interventions such as low-emission zones, traffic restrictions, and mobility transitions to improve environmental quality and public health \citep{Rodriguez2022,Borowska2026}. At the same time, growing attention has been devoted to hyperlocal air-quality monitoring and citizen engagement \citep{Qamar2023,Yang2026}, environmental justice and unequal exposure to pollution \citep{Moreno2016}, and urban living labs as spaces for experimentation and collective learning \citep{voytenko2016}. Together, these developments suggest that improving urban environmental conditions depends not only on the effectiveness of policies themselves but also on how differently affected residents engage in collective responses \citep{thomas2016,Zografos2020,Rodrigues2021,Qamar2023,Yang2026,Jones2026,Borowska2026,Mombelli2026}. As a shared urban resource from which no resident can be excluded and for which no resident is individually responsible, clean air presents a classic collective-action problem \citep{hardin1968}. Whether cooperation materialises, and who ultimately bears its costs, is therefore a question of urban governance as much as of individual behaviour \citep{Bulkeley2013}. 

Barcelona (Spain), a densely populated Mediterranean city of 1.71 million inhabitants occupying 101.35 km$^2$, provides a representative example. Although air quality has improved over recent decades, nitrogen dioxide (NO$_2$), primarily associated with motorised road traffic, remains the city's most persistent air-quality concern. To complement the official monitoring network and the public official reports \citep{Borrell2025}, the \textit{xAire} citizen science campaign deployed a high-density network of passive samplers across Barcelona and measured an average \NOx{} concentration of 49~$\mu$g/m$^3$, above both the European Union and World Health Organization reference values in force at the time \citep{perello2021}. This estimate also exceeded the values reported in official municipal health assessments based on a small number of fixed monitoring stations \citep{perello2021}. More importantly, the campaign revealed substantial variation in exposure across neighbourhoods, demonstrating how high-resolution citizen science monitoring can uncover environmental inequalities that remain hidden in conventional city-scale indicators \citep{perello2021,Perello2021Data,Perello2021Methods}. 

Beyond the \textit{xAire} citizen science air quality monitoring campaign, but during the same period, health and well-being concerns motivated a series of urban transformations in Barcelona \citep{mueller2020,Borrell2025}, including the expansion of pedestrianised areas, and the development of the  Barcelona \textit{Superilla} (Superblock) programme, which seeks to redistribute urban space away from private vehicles and towards public use, green infrastructure, and healthier living environments \citep{Satorras2020,Deboeck2026}. Yet these interventions unfold in a city where environmental exposure is already highly uneven, with substantial spatial variations in air quality and vulnerability, despite a relationship with socio-economic status that is neither uniform nor straightforward \citep{Moreno2016,saezlopezcasasnovas2019,Martori2022}. While such policies may reduce overall pollution levels \citep{Rodriguez2022,Perez2025}, they also redistribute environmental costs and benefits across residents, neighbourhoods, often generating new tensions and controversies around accessibility, liveability, economic activity, displacement, and environmental justice \citep{anguelovski2018,Zografos2020,Anguelovski2023,saezlopezcasasnovas2019,Martori2022,Perez2025,Mombelli2026}.

In this context, understanding how residents respond to collective challenges under unequal conditions is critical for designing effective environmental policies. The collective-risk dilemma (CRD) provides a useful experimental framework for exploring how individuals respond to shared threats when success depends on joint action \citep{milinski2008}. Free-riding on others' contributions is a robust feature of public-goods settings, and in the laboratory it is normally held in check by the willingness of cooperators to punish those who withhold, even at a cost to themselves \citep{fehrgachter2000}. When participants begin with unequal resources, the distribution of effort often becomes unfair in a particular direction: the poorest contribute disproportionately more to the public good, while wealthier individuals free-ride on their relative security \citep{tavoni2011,vicens2018resource,burtonchellew2013}. Heterogeneity itself is not neutral either, since groups whose members start from the same position tend to sustain higher contributions than groups that do not \citep{cherrykrollshogren2005}. Whether and how such heterogeneity harms collective success remains contested; experimental work finds that endowment heterogeneity by itself need not reduce success rates \citep{waichman2021}, while theory shows that outcomes depend on how risk and wealth classes interact \citep{vasconcelos2014,pacheco2024}.

This literature has treated inequality almost exclusively as a matter of degree, more or less unequal, higher or lower endowment ratios. Urban inequality does not come only in degrees. It comes in configurations. A city where two districts out of six carry most of the pollution burden is a different collective-action problem from one where four out of six do, even when the ratio between the most and least exposed is identical. What matters is therefore not only how unequal a city is, but how that inequality is distributed across the population that must act together, and whether a given distribution opens a cooperative or an inequitable pathway to a shared target. Existing experiments have primarily examined how resource inequality affects cooperation, providing limited evidence on whether different distributions of disadvantage produce distinct cooperative dynamics, fairness outcomes, or underlying behavioural patterns \cite{vicens2018resource, cherrykrollshogren2005, waichman2021}.

\begin{figure*}[tbp]
\centering
\includegraphics[width=\textwidth]{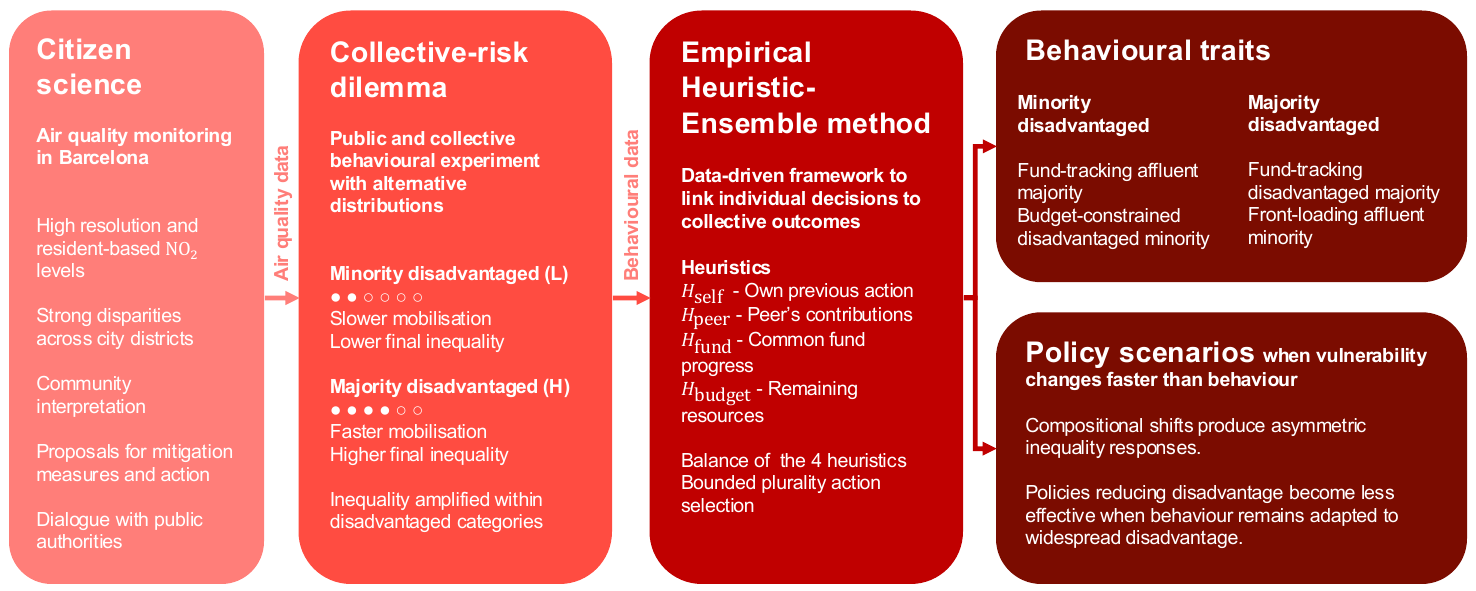}
\caption{Conceptual overview of the study. Citizen science air-quality monitoring is used to construct alternative distributions of environmental disadvantage, which are translated into a collective-risk dilemma played by Barcelona residents. The Empirical Heuristic-Ensemble method identifies behavioural mechanisms underlying cooperation and supports virtual policy scenarios that explore how collective outcomes change as environmental disadvantage is redistributed. 
}
\label{fig:workflow}
\end{figure*}

To address this gap, we draw on a public and collective participatory experiment \citep{Perello2012,sagarra2016,vicens2018lab,Perello2022SMet,perello2024citizen} conducted in Barcelona within the \textit{xAire} citizen science air-quality initiative \citep{perello2021}. Participants recruited in public urban spaces engaged in a CRD game framed around air-pollution mitigation goals. Each participant was assigned an initial endowment derived from the measured \NOx{} level of their residential district, so that lower endowments corresponded to greater environmental disadvantage, represented by higher exposure to air pollution and its health consequences. The common target was to reach a collective threshold enabling \NOx{} mitigation actions around public schools. The design contrasts two distributions of environmental disadvantage with the same endowment ratio and total group resources: one in which the most exposed are a minority of the group and one in which they are the majority. Participants' choices, together with demographic and attitudinal survey data, provide the empirical foundation of this study \citep{sadurní2026cdata}. 

Descriptive comparison alone cannot explain why two distributions of the same inequality ratio generate different collective outcomes, nor can an experiment observe all possible distributions of disadvantage. To address both questions, we combine the experiment with the Empirical Heuristic-Ensemble (EHE) framework, a non-parametric agent-based approach calibrated directly from observed decisions \citep{sadurní2026method}. The framework links individual decisions to collective outcomes, reveals the behavioural mechanisms underlying the observed cooperative regimes, and enables the exploration of distributions and policy-relevant scenarios that were never directly observed. 

Our findings show that the distribution of environmental disadvantage plays a decisive role. Groups almost always reached the collective target, yet the two unequal configurations diverged on outcomes that cities care about: the inequality left behind by successful cooperation and the pace at which collective effort accumulated. These configurations are not simply different points on a common severity scale but distinct cooperative regimes. We further examine how collective outcomes respond when the distribution of disadvantage changes while behavioural responses remain adapted to previous conditions \citep{thomas2016,Jones2026}. Figure~\ref{fig:workflow} summarises the overall approach, from citizen science air-quality monitoring through behavioural experimentation and modelling to the implications for urban environmental governance.

\section{A citizen science collective-risk experiment in Barcelona}
\label{sec:experiment}

\subsection{Experimental setup and data}

The experiment emerged as one of the participatory outputs of the citizen science campaign \textit{xAire} \citep{perello2021}. Beyond generating high-resolution measurements of NO$_2$ exposure across Barcelona \citep{Perello2021Data,Perello2021Methods}, the campaign returned the results to participating schools, families, and neighbourhood communities, who discussed the observed inequalities in air quality in relation to traffic density, green spaces, health impacts, and possible mitigation measures \citep{perello2021}. Participants in the \textit{xAire} campaign not only interpreted the evidence autonomously but also formulated diagnoses of local environmental problems, proposed interventions, engaged in dialogue with municipal authorities, and, in several cases, initiated local advocacy and environmental-improvement actions. Air-quality monitoring thus became a broader process of collective reflection on environmental inequalities, their consequences for urban life, and the shared responsibilities involved in addressing them. 

The collective-risk dilemma (CRD) experiment reported here was conceived as a continuation of this process. While the \textit{xAire} campaign made differences in environmental exposure visible and stimulated discussion about possible responses within participating schools, families, and neighbourhood communities, the experiment explored how residents from the broader population might cooperate when confronted with a shared environmental challenge under unequal conditions. The experimental design followed the standard CRD introduced by \citet{milinski2008}, involving groups of six participants per game. Unlike the original CRD formulation, however, participants did not face identical stakes. Instead, endowments were derived from the air quality of participants' district of residence, so that differences in environmental exposure translated into differences in resources for collective action. Lower endowments corresponded to higher \NOx{} exposure, representing a stylised scenario in which greater environmental disadvantage is associated with fewer resources to address it collectively. This allocation does not imply that participants living in more polluted districts necessarily have lower socioeconomic status or financial resources, it simply assumes that they have fewer resources \emph{available} to contribute to the collective action. In this way, the experiment used the environmental disparities revealed by the \textit{xAire} campaign, to construct unequal resource distributions and investigate the challenges of coordinating collective responses across unequally affected populations under different configurations of environmental disadvantage.

The experiments were conducted between April and June 2018 at two public venues in Barcelona, Parc de la Ciutadella and the Centre de Cultura Contemporània de Barcelona (CCCB) \citep{sadurní2026cdata}. The sessions took place amid intense public debate about urban environmental policies, including the expansion of pedestrianised areas and the emerging Superblock programme, which had become highly visible examples of Barcelona's efforts to improve air quality, public health, and urban liveability \citep{Deboeck2026}. Sessions coincided with major public events, including the \textit{Festa de la Ciència}, allowing the recruitment of participants from a broad range of ages, educational backgrounds, employment situations, and districts of residence. Unlike conventional laboratory experiments relying primarily on student populations, this approach enabled participation from residents drawn from across the city. The study followed a lab-in-the-field approach implemented through a digital citizen science platform \citep{sagarra2016,vicens2018lab}. Conducting the experiment in public and contextually relevant urban settings allowed residents to engage with a problem directly connected to their everyday environments and experiences \citep{Perello2012,Perello2022SMet,perello2024citizen}. The CRD was framed around a shared objective of reducing \NOx{} exposure around public schools in Barcelona, thereby linking individual decisions to a collective effort to improve air quality and public health across the city.

After data cleaning and preprocessing, the final dataset comprises 77 valid games involving 462 participants. Of these, 6 games (36 participants) were played under the Equal treatment, 27 (162 participants) under the minority disadvantaged treatment (L), and 44 (264 participants) under the majority disadvantaged treatment (H). See treatments in Section \ref{Sec:GameMech} below and in Table \ref{tab:compositions}. The sample is gender-balanced (50.4\% women, 45.7\% men, 1.7\% other, and 2.2\% no answer) and spans all age groups, from 14--19 years (21.0\%) to 65 years and over (0.9\%). Most participants reported higher education (72.1\%), followed by secondary education (17.3\%) and primary or no formal education (9.7\%). Participants also represented diverse employment situations and income levels, with 53.7\% employed, 25.8\% studying, 13.0\% both working and studying, and 6.1\% neither. Self-reported economic status was middle income for 48.7\% of participants, low income for 20.6\%, no income for 19.7\%, and high income for 4.5\% (6.5\% did not answer). Residents from all ten Barcelona districts participated, accounting for 71.2\% of the sample. The remaining 28.8\% reported residences outside Barcelona, a city embedded within a larger metropolitan area, and were assigned the city-wide average NO$_2$ exposure level for endowment allocation.

The dataset contains participants' district of residence and associated \NOx{} exposure, the initial endowment assigned, round-by-round contributions, socio-demographic information, and post-game survey responses concerning climate-change awareness and perceptions of fairness. Detailed sample characteristics, data-cleaning procedures, survey instruments, and the complete dataset are described in the companion data article \citep{sadurní2026cdata}.

\subsection{Game mechanics and inequality treatments}
\label{Sec:GameMech}

\begin{table}[tbp]
\centering
\caption{Group structure under each treatment. E represents equal endowments, L a minority disadvantaged distribution, and H a majority disadvantaged distribution. All groups have the same total endowment but differ in the distribution of disadvantage and the ratio of the endowment gap. Endowments were assigned from district-level air-quality levels, with participants from more polluted districts receiving lower endowments.}
\label{tab:compositions}
\begin{tabular}{lccc}
\toprule
Treatment & More exposed & Less exposed & Gap \\
\midrule
Equal (E) & --- & --- & none \\
Unequal-L (L) & 2 at 24~MU & 4 at 48~MU & 1:2 \\
Unequal-H (H) & 4 at 30~MU & 2 at 60~MU & 1:2 \\
\bottomrule
\end{tabular}
\end{table}

To investigate cooperative behaviour under resource inequality in the context of urban climate action, participants engaged in a stylised CRD game. The design draws on prior frameworks used to study public goods dilemmas under threat and inequality \citep{milinski2008,waichman2021,vicens2018resource,pacheco2024}. The game simulates a scenario where participants, despite unequal starting resources, must coordinate voluntary contributions to achieve a shared mitigation target $T$.

Each game involves $N=6$ players and $R=10$ rounds. The group size of six follows the CRD paradigm as originally formulated \citep{milinski2008} and retained by subsequent work \citep{tavoni2011,waichman2021}: it is large enough that no single participant can secure the target alone, so the outcome genuinely depends on coordination, while remaining small enough that each participant can track what the others are doing from round to round. Larger groups dilute individual responsibility without changing the structure of the dilemma, and theoretical work on collective risk finds that the effect of risk on cooperation is in fact strongest in small groups \citep{santospacheco2011}. Initial endowments are denoted by $e^{\omega}_{0,i}$, measured in arbitrary Monetary Units (MU), and participants choose contributions $c^{\omega}_{k,i} \in \{0,2,4\}$~MU per round $k$ from their remaining capital. When a participant has already contributed their entire endowment, the only feasible contribution in subsequent rounds is 0. Contributions accumulate in a common fund $\phi^{\omega}_{k}=\sum_{k'=1}^{k}\sum_{i=1}^{N} c^{\,\omega}_{k',i}$. 

The three treatment configurations are
\begin{equation}
e^{\omega}_{0,i} =
\begin{cases}
40~\text{MU}, & \omega = \text{E},\ \forall i ,\\
24~\text{MU}, & \omega = \text{L},\ i \le 2 ,\\
48~\text{MU}, & \omega = \text{L},\ i > 2 ,\\
30~\text{MU}, & \omega = \text{H},\ i \le 4 ,\\
60~\text{MU}, & \omega = \text{H},\ i > 4 .
\end{cases}
\label{eq:endowments}
\end{equation}
Table~\ref{tab:compositions} sets out the three treatments side by side. The Equal (E) treatment is the egalitarian baseline. The Unequal-L (L) treatment allocates 24~MU to two participants and 48~MU to four, a setting where the disadvantaged form a minority; it contains the lowest individual endowment in the experiment. The Unequal-H (H) treatment allocates 30~MU to four participants and 60~MU to two, a setting where the disadvantaged form the majority; it contains the highest individual endowment. Although both unequal treatments share the same 1:2 endowment ratio, they differ simultaneously in the number of disadvantaged participants and in the absolute size of the endowment gap separating disadvantaged and advantaged positions. 

Also, following \citet{milinski2008}, each treatment contains the same total initial endowment,
\begin{equation}
\sum_{i=1}^{N} e^{\omega}_{0,i} = 240~\text{MU}, \qquad
\forall \omega \in \{\text{E},\text{L},\text{H}\},
\label{eq:totalwealth}
\end{equation}
and participants are instructed that their shared goal is to collectively reach a fixed target $T = 120$~MU within ten rounds, defined as half of the group's total initial capital. This target represents a symbolic threshold for taking action to lower air pollution level of \NOx{} in Barcelona. Player $i$'s endowment evolves as $e^{\omega}_{k,i} = e^{\omega}_{0,i} - \sum_{k'=1}^{k} c^{\omega}_{k',i}$, and the final payoff is
\begin{equation}
p^{\omega}_{R,i} =
\begin{cases}
e^{\omega}_{R,i}, & \phi^{\omega}_{R} \ge T ,\\
0, & \phi^{\omega}_{R} < T .
\end{cases}
\label{eq:payoff}
\end{equation}
If the group reaches the target, each participant retains whatever capital they have not contributed; if not, all participants lose their remaining capital and no action against the collective risk is taken. This binary payoff structure reinforces the irreversible nature of collective inaction on environmental threats, and participants were fully informed of these consequences before playing.

\section{Cooperation under two shapes of inequality: empirical results}
\label{sec:empirical}

\begin{table*}[tbp]
\centering
\caption{The three treatments and their empirical outcomes for successful games. E denotes equal endowments, L a minority disadvantaged distribution, and H a majority disadvantaged distribution. Majority disadvantaged groups ended with the highest levels of inequality. Gini values are mean $\pm$ standard error across games ($5$, $27$, and $42$ for E, L, and H, respectively).}
\label{tab:empirical}
\begin{tabular}{lccc}
\toprule
 & Equal & L-minority disadvantaged & H-majority disadvantaged \\
\midrule
Endowments (MU) & $6\times 40$ & $2\times 24,\ 4\times 48$ & $4\times 30,\ 2\times 60$ \\
Games (successful/total) & 5/6 & 27/27 & 42/44 \\
Initial Gini $G_{i}$ & 0 & 0.133 & 0.167 \\
Final Gini $G_{f}$ & $0.279 \pm 0.056$ & $0.291 \pm 0.015$ & $0.405 \pm 0.015$ \\
Median goal round & 8 & 9 & 8 \\
\bottomrule
\end{tabular}
\end{table*}

We analyse the full set of contributions across 77 CRD games: 6 under the Equal treatment (E), 27 under the minority disadvantaged treatment (L), and 44 under the majority disadvantaged treatment (H) (Table~\ref{tab:empirical}). The Equal treatment serves as a reference condition, while the primary comparison concerns the two alternative disadvantage distributions, L and H. Nearly all games reached the collective target: 74 of 77 (96.1\%), with one failure under E and two under H. Because the number of failures is too small for robust comparison, all analyses in this section focus on successful games. 

This rate is higher than the roughly 50\% of the original collective-risk experiments \citep{milinski2008} and than most subsequent studies \citep{milinski2011,tavoni2011}, and two features of our setting plausibly account for the difference. The first is the target itself, which was fixed, announced, and unambiguous, and a threshold known with certainty shifts the collective-risk dilemma towards a coordination game, making target attainment a more salient and predictable collective objective \citep{barrettdannenberg2012}. This is a design property rather than an accident: environmental agreements are more likely to succeed when they restructure incentives so that cooperation aligns with participants’ interests \citep{barrett2003}, and a concrete, local, verifiable target does exactly that. The second is where the game was played. As mentioned before, participants took part in public spaces during city events and pursued a mitigation goal framed around air quality in their own districts, rather than in a laboratory setting where monetary payoffs are the primary incentive. Previous citizen science or public experiments \cite{sagarra2016,perello2024citizen} have reported similarly high levels of cooperation in socially and environmentally relevant contexts, including climate action \citep{vicens2018resource}, gender-related one-shot dyadic games in public spaces \citep{cigarini2020}, and mental health care provision across both common-resource dilemmas and dyadic experimental settings \citep{cigarini2018}.

\subsection{Final outcomes and fairness}

\begin{figure*}[tbp]
\centering
\includegraphics[width=\textwidth]{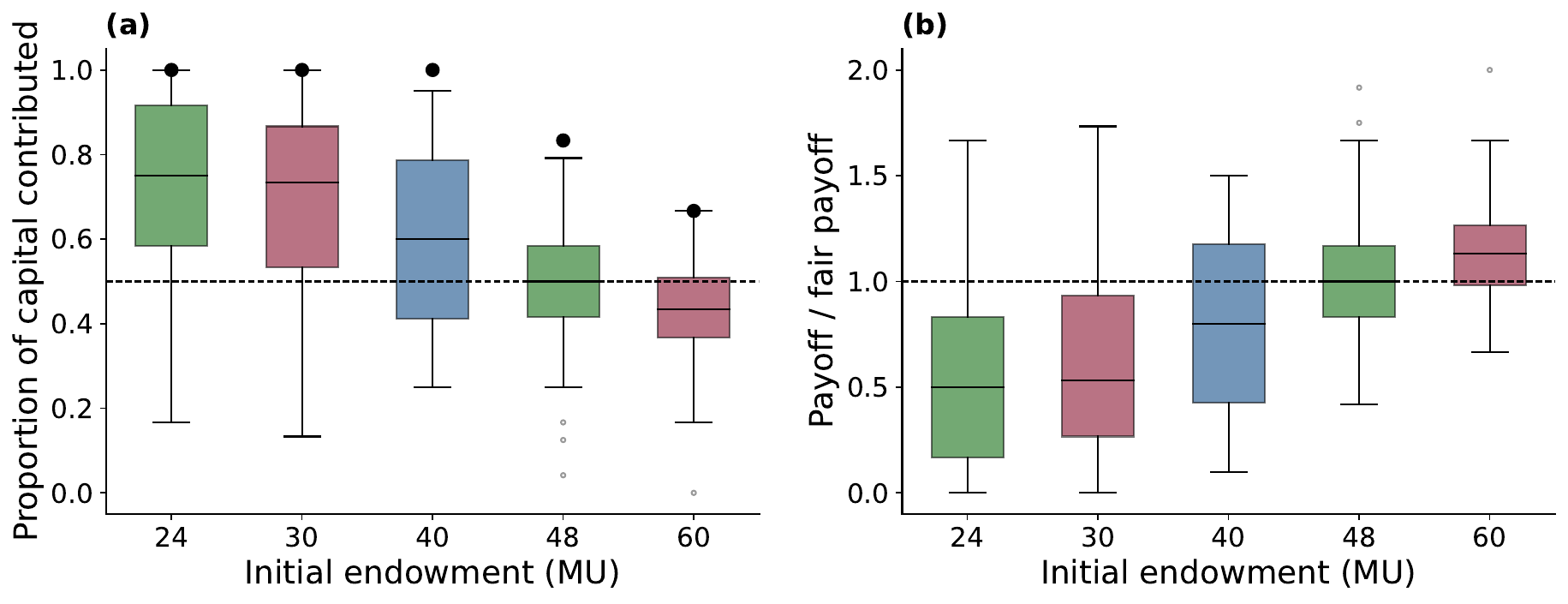}
\caption{Effort and outcomes relative to the proportional-fairness benchmark, by initial endowment. (a)~Proportion of initial capital contributed; the dashed line marks the 50\% fair share and the dots the maximum achievable proportion given the 4~MU per-round cap. (b)~Final payoff normalised by the fair payoff $e_{0}/2$; the dashed line marks the fair value. Box colours indicate treatment-specific endowments: L (green; 24 and 48 MU, minority disadvantaged), H (red; 30 and 60 MU, majority disadvantaged), and E (blue; 40 MU, equal endowments). Proportion contributed decreases monotonically with endowment, and only the two highest endowments end at or above their fair payoff.
}
\label{fig:fairness}
\end{figure*}

\begin{figure*}[tbp]
\centering
\includegraphics[width=\textwidth]{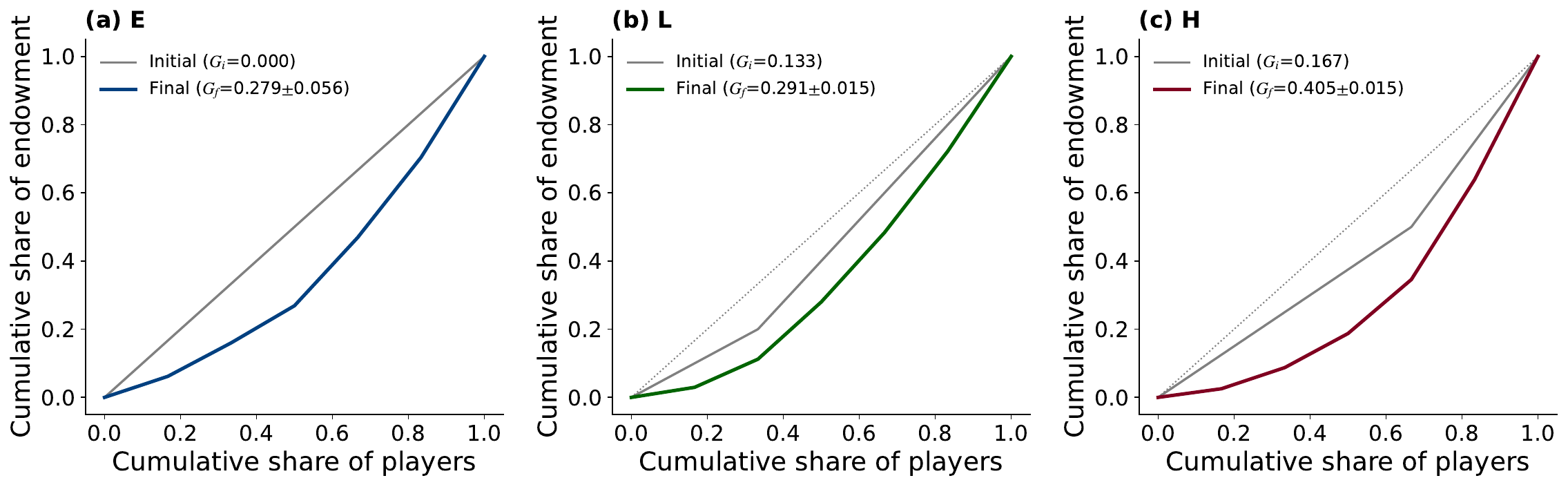}
\caption{Lorenz curves and Gini coefficients for the three treatments: (a)~Equal (E), (b)~Unequal-L (minority disadvantaged), and (c)~Unequal-H (majority disadvantaged). The grey curves show the initial wealth distribution and the coloured curves the mean final distribution. Collective success amplifies rather than reduces inequality in all treatments, with the largest increase occurring under the majority disadvantaged distribution (H).}
\label{fig:lorenz}
\end{figure*}

Rather than focusing on whether groups can achieve collective goals, our analysis primarily examines how collective success is achieved under different distributions of environmental disadvantage. In the unequal treatments, several fairness notions are available: equal final payoffs, equal absolute contributions, or equal proportional effort. Which one participants actually apply matters, because behaviour in distributive settings is shaped not only by what a person receives but by how that compares with what others receive \citep{fehrschmidt1999}, and the three notions rank the same outcome very differently. Following \citet{vicens2018resource}, who showed that proportional effort best matches empirical behaviour in comparable settings, we adopt \emph{relative fairness}: each participant should contribute 50\% of their initial endowment, $\sum_{k=1}^{R} c^{\omega}_{k,i} = e^{\omega}_{0,i}/2$. Under this rule the inequality of final payoffs would exactly mirror that of initial endowments. A survey asked participants whether contributions should be proportional to available resources, such that wealthier individuals contribute more than poorer ones. This principle received broad support (82.2\%), and endorsement was independent of participants' own endowment (Spearman's $\rho=-0.03$, $p=0.48$; Supplementary S1).

The CRD behavioural data tell a different story (Fig.~\ref{fig:fairness}). Participants in the lower-endowment categories contributed well above the 50\% benchmark, committing a substantially larger share of their available capital to secure the group's success, while participants with higher endowments contributed significantly less than their proportional share. The arithmetic is stark: an average contribution of 2.4~MU per round amounts to 100\% of the capital of a participant starting with 24~MU, but only 40\% for one starting with 60~MU. Equal monetary contributions represent vastly different levels of individual sacrifice. A regression of round-level proportional effort confirms this unequal sacrifice ($\beta = -0.000934$ per MU, $p \approx 4\times10^{-35}$, game-clustered standard errors): participants starting with 24 MU contributed a substantially larger share of their initial endowment over the ten rounds than those starting with 60 MU (73\% versus 43\%; Supplementary S2). Consequently, mean payoffs fall below the fair benchmark for the three lower endowments (deviations of $-5.59$, $-5.81$ and $-3.73$~MU for 24, 30 and 40~MU respectively) and reach or exceed it for the 48 and 60~MU groups ($+0.87$ and $+4.36$~MU). For participants endowed with 60~MU even the lower quartile of normalised payoffs sits near the fair value, whereas for the most vulnerable categories all three quartiles lie entirely beneath it. Variability is also broader within the lower-endowment groups when effort is measured as a proportion of the endowment: the variance in proportional effort among disadvantaged players is $2.9$--$3.0$ times that of advantaged participants in both unequal treatments (Levene’s test, $p < 0.0001$; Supplementary S3).

A first comparison of the two unequal treatments shows no marked differences in the relative gap between rich and poor players. A closer look at proportional contributions, however, reveals a subtle divergence: participants in the L treatment, at both endowment levels, contribute a higher proportion of their initial capital than their counterparts in H (Fig. \ref{fig:fairness}). In the L (minority disadvantaged) distribution, the advantaged participants (48 MU) do their share, while the disadvantaged participants (24 MU) contribute at levels comparable to those of the majority advantaged group. In contrast, the H (majority disadvantaged) distribution creates a different cooperative regime. Perhaps because the disadvantaged majority (30 MU) can collectively achieve the target by themselves, the advantaged minority (60 MU) contributes less and is more likely to free ride on the efforts of others.

To quantify the redistributive consequences of cooperative behaviour, we computed the Gini coefficient of final endowments for each successful game. Inequality increased across all treatments (Fig.~\ref{fig:lorenz}; Table \ref{tab:empirical}), with the largest increase occurring in the majority disadvantaged distribution. The difference between the two unequal treatments was substantially greater than expected under random relabelling of games (permutation test, $p < 0.0001$; Supplementary S4). These results show that pursuing a common environmental goal can amplify rather than reduce inequality, and that the resulting redistributive outcomes depend strongly on how disadvantage is distributed across participants. Notably, post-game inequality in the Equal treatment fell within the uncertainty bounds of the minority disadvantaged distribution (L), suggesting that cooperative dynamics alone can generate disparities comparable to those observed under initial disadvantage (Supplementary S5).

\subsection{Temporal dynamics}

\begin{figure*}[tbp]
\centering
\includegraphics[width=\textwidth]{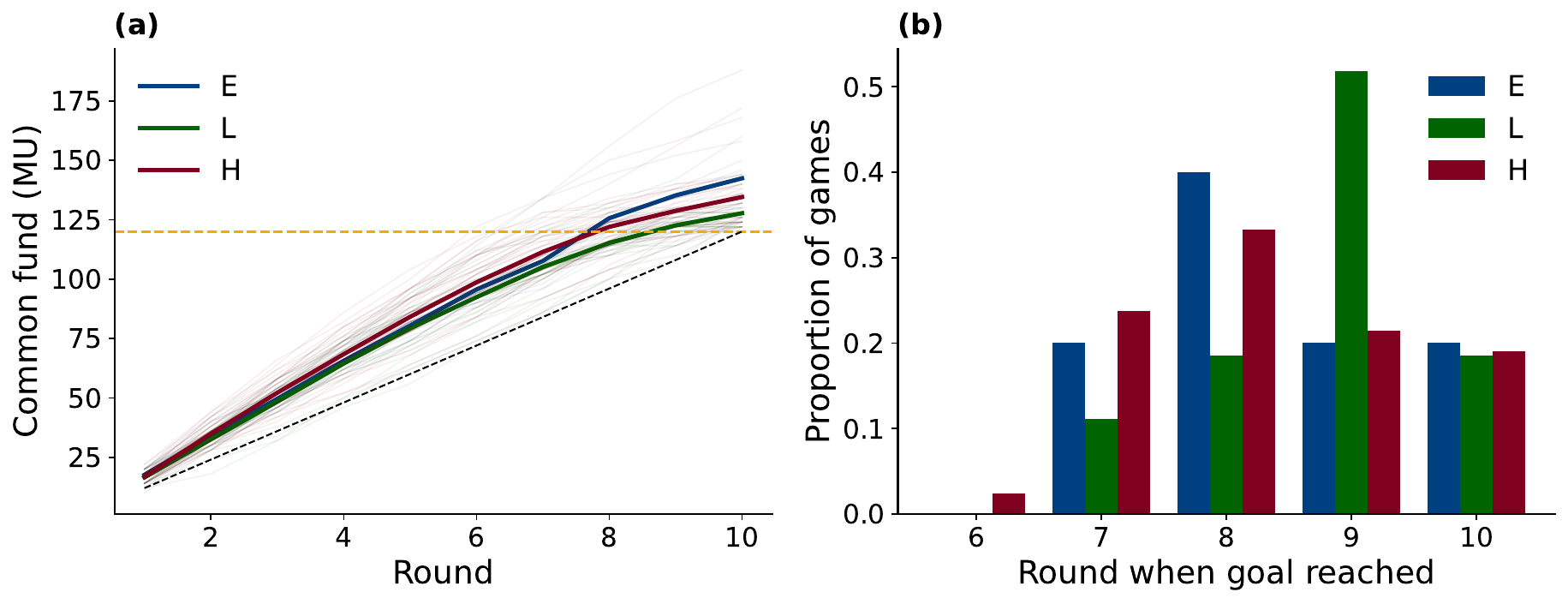}
\caption{Temporal dynamics of cooperation. (a)~Common-fund trajectories by treatment; the orange dashed line marks the 120~MU target and the black dashed line the fair pace of 12~MU per round; thin lines are individual games, thick lines treatment means (E, blue; L, green; H, red; ordered by final fund contribution from high to low). (b)~Distribution of the round in which the target was first reached, by treatment. For each round, treatments are shown from left to right as E (equal endowments), L (minority disadvantaged), and H (majority disadvantaged). The treatments exhibit distinct mobilisation dynamics, with H tending to reach the collective target earlier than L.}
\label{fig:temporal}
\end{figure*}

Cooperation also has a clock. Contributions are front-loaded: early rounds are dominated by non-zero contributions for more than 95\% of participants, and average contributions decline systematically as the collective target approaches, with some participants shifting to zero contributions once success is perceived as assured, a pattern consistent with prior CRD findings \citep{milinski2008}. Almost all successful games accumulate resources faster than the fair pace of 12~MU per round and reach the 120~MU threshold well before the final round (Fig.~\ref{fig:temporal}a). This front-loaded dynamic contrasts with earlier experiments in which successful groups typically reached the goal only at the last moment \citep{milinski2008,milinski2011,waichman2021}.

Cooperation differs between treatments not only in where it ends but in how it is paced. We summarise pacing here by the round at which the target is first reached, which is the most direct summary available from the present data; a fuller characterisation of the shape of the contribution trajectory, rather than a single point on it, is a natural extension we return to in the limitations. Timing differs by treatment (Fig.~\ref{fig:temporal}b). Among successful games, the round at which the target is first reached peaks at round 8 under E and H and at round 9 under L. Around 60\% of H and E games secure the target between rounds 6 and 8, whereas around 70\% of L games do so only in rounds 9 and 10.  Groups in which the disadvantaged form the majority mobilise earlier, suggesting a stronger collective drive to secure mitigation when those most affected by poor air quality dominate the group.

\section{The Empirical Heuristic-Ensemble method}
\label{sec:model}

To investigate the behavioural mechanisms underlying the observed cooperation dynamics, we adopt a data-driven framework that links individual decisions to collective outcomes. Specifically, we use the Empirical Heuristic-Ensemble (EHE) method, which infers decision-making rules directly from the experimental data and allows us to reconstruct group-level dynamics from empirically grounded behavioural responses \citep{sadurní2026method}. From the experimental database \citep{sadurní2026cdata}, we extract conditional contribution probabilities and use them to define up to four decision heuristics, as described in detail in a companion methodological publication \citep{sadurní2026method}. These heuristics capture the main sources of information available to participants when deciding how much to contribute \citep{sadurní2026cdata}, including the state of the common fund and the behaviour of other group members. Rather than assigning fixed behavioural types to individuals, the EHE method represents decisions as the outcome of a competition among empirically calibrated heuristics.

Each heuristic provides a cognitively accessible response to the feedback displayed to participants after every round of the game. Following the bounded-rationality perspective of \citet{simon1955}, the method assumes that participants respond to information available at the current decision point, without requiring long memories of previous rounds' decisions or explicit modelling of others’ intentions. Each heuristic focuses on a single aspect of the available feedback: \Hself{} conditions on the participant's own contribution in the previous round; \Hpeer{} on the aggregate contribution of the other group members; \Hfund{} on the cumulative value of the common fund; and \Hbudget{} on the fraction of the participant's initial endowment that has already been spent. For each heuristic, a separate conditional-probability matrix is estimated for each initial endowment level from the experimental data \citep{sadurní2026cdata}. These matrices are then averaged across rounds to preserve statistical power while capturing behavioural differences between less- and more-endowed participants \citep{sadurní2026method}.

\begin{table*}[tbp]
\centering
\caption{Validation of the EHE method against the experimental data. Panel (a) reports quantities defined at the level of the group and is therefore broken down by group distribution; panel (b) reports quantities defined at the level of the individual participant and is broken down by endowment. For each indicator we report a single divergence measure \citep{sadurní2026method}. DTW denotes dynamic time warping between the empirical and simulated curves, JS the Jensen--Shannon divergence between the empirical and simulated distributions, and nMSE the mean squared error normalised by the range of the empirical series. The relatively low JS divergences (0.067–0.109) and nMSE values (0.009–0.037), together with the reproduction of the main aggregate trends, support a pattern-oriented validation of the EHE method, although final inequality is systematically underestimated.}
\label{tab:validation}
\begin{tabular}{lcc}
\multicolumn{3}{c}{\textit{(a) By distribution}}\\[3pt]
\toprule
 & Minority disadvantaged & Majority disadvantaged \\
\midrule
Final Gini $G_f$, experimental & $0.291 \pm 0.015$ & $0.405 \pm 0.015$ \\
Final Gini $G_f$, EHE          & $0.246 \pm 0.010$ & $0.365 \pm 0.011$ \\
Lorenz curve, DTW              & 0.136 & 0.119 \\
Common-fund trajectory, DTW    & 18.37 & 17.86 \\
\bottomrule
\end{tabular}

\vspace{10pt}

\begin{tabular}{lcccc}
\multicolumn{5}{c}{\textit{(b) By endowment}}\\[3pt]
\toprule
 & 24~MU & 30~MU & 48~MU & 60~MU \\
\midrule
Payoff distribution, JS      & 0.109 & 0.067 & 0.069 & 0.090 \\
Mean contributions, nMSE     & 0.009 & 0.013 & 0.031 & 0.037 \\
\bottomrule
\end{tabular}
\end{table*}

Simulating exactly 6 Equal, 27 minority disadvantaged and 44 majority disadvantaged games so that the synthetic sample has the same size and configuration as the experimental one, and comparing synthetic and empirical macro-indicators, we find that \Hfund{} most consistently reproduces the temporal patterns of contributions and of fund accumulation, suggesting that the progression of the common fund acts as a salient feedback signal, while \Hself{} aligns best with final payoff distributions. No single heuristic is competitive across all indicators simultaneously. The similarity metrics behind these comparisons, and the full validation scorecard, are reported in the companion methods article \citep{sadurní2026method}. 

A complementary analysis examined whether the behavioural regularities captured by the heuristics correspond to participants' self-reported decision strategies. In particular, a survey item asked participants whether they tend to cooperate conditionally, that is, whether they contribute more when others contribute more and less when others contribute less. However, self-reported conditional cooperation aligns only weakly with observed behaviour. On average, participants do track their peers: when co-players gave more in one round, they gave slightly more in the next, but the effect is small and only borderline significant once we account for players in the same game not being independent (cluster-robust regression, $p = 0.047$; Supplementary S6), and participants' survey responses do not predict the extent to which their decisions follow peer contributions (interaction term, $p = 0.776$; Supplementary S6). This suggests that responses to peer behaviour are only partially accessible through self-report. \Hpeer{} should therefore be interpreted as a behavioural regularity inferred from observed decisions rather than as a consciously formulated or previously articulated decision rule. Finally, it is worth noting that a survey item on perceived exposure inequality correlates weakly with measured NO$_2$ (Spearman's $\rho = -0.11$, $p = 0.03$) but does not itself predict this additional effort among disadvantaged participants (Spearman's $\rho = -0.02$, $p = 0.88$ (24 MU); Supplementary S7).

Most importantly, the EHE method is able to integrate the four heuristics into a single cognitive architecture. At each round $k$, every agent $i$ evaluates all four heuristics, each yielding a candidate contribution $c^{\omega,h}_{k,i} \in \{0,2,4\}$~MU. These candidates form a decision vector
\begin{equation}
\boldsymbol{c}^{\omega}_{k,i} =
\left( c^{\omega,\mathrm{self}}_{k,i},\ c^{\omega,\mathrm{peer}}_{k,i},\
c^{\omega,\mathrm{fund}}_{k,i},\ c^{\omega,\mathrm{budget}}_{k,i} \right),
\label{eq:decisionvector}
\end{equation}
whose components may coincide or conflict, spanning $3^4 = 81$ combinations. The executed contribution is the plurality winner,
\begin{equation}
c^{\omega}_{k,i} =
\begin{cases}
\mathrm{mode}\!\left(\boldsymbol{c}^{\omega}_{k,i}\right), &
\text{if a unique mode exists,} \\
\mathrm{Uniform}\!\left(\mathrm{modes}(\boldsymbol{c}^{\omega}_{k,i})\right), &
\text{otherwise.}
\end{cases}
\label{eq:plurality}
\end{equation}
This rule formalises the idea that simulated agents weigh competing behavioural drivers and resolve their actions through bounded plurality. From a theoretical standpoint the EHE method is non-parametric with no behavioural weights, and no assumed proportions of strategy types. It belongs to the bottom-up tradition in which collective regularities are grown from simple local rules that place only bounded demands on each agent's information and computation \citep{epsteinaxtell1996}, and it is in line with calls for empirically grounded, heterogeneous-agent approaches to climate-relevant economic behaviour \citep{farmer2015,axtell2025,hepburn2025}, and with a growing body of work modelling heterogeneous decision rules in collective-risk settings \citep{terrucha2024}. Validated against the experimental data using the same group configurations and sample sizes, the EHE method is able to reproduce the empirical cooperation dynamics across the macro-indicators reported in Table~\ref{tab:validation}. Following a pattern-oriented validation approach \citep{grimm2005}, the method captures the temporal evolution of the common fund, with similar dynamic time warping (DTW) distances for minority- and majority disadvantaged groups (18.37 and 17.86, respectively). It also captures the different magnitudes of inequality growth across the two unequal configurations, although it systematically underestimates the final Gini coefficient in both (0.246 vs. 0.291 in L, and 0.365 vs. 0.405 in H). At the individual level, simulated contribution patterns and payoff distributions also show relatively low divergences from the empirical data across all four endowment levels (Table \ref{tab:validation}). Although these metrics do not have standardized acceptance thresholds, the low distributional divergences and normalised errors, together with the reproduction of the main temporal and inequality patterns, indicate a reasonable agreement with the experimental data.

This systematic underestimation is informative. Because simulated decisions are generated from empirically estimated behavioural rules, the method reproduces typical behaviour well but rarely produces the most extreme individual choices. Participants at the lowest endowments in the experiment sometimes contributed nearly everything they had, round after round; the method does not consistently reproduce such sustained contributions, which may explain why simulated final inequality remains below the observed values, consistent with the behavioural clusters reported by \citet{vicens2018resource}.

\section{Inside the alternative distributions: mechanism analysis}
\label{sec:mechanisms}

\begin{figure*}[tbp]
\centering
\includegraphics[width=0.8\textwidth]{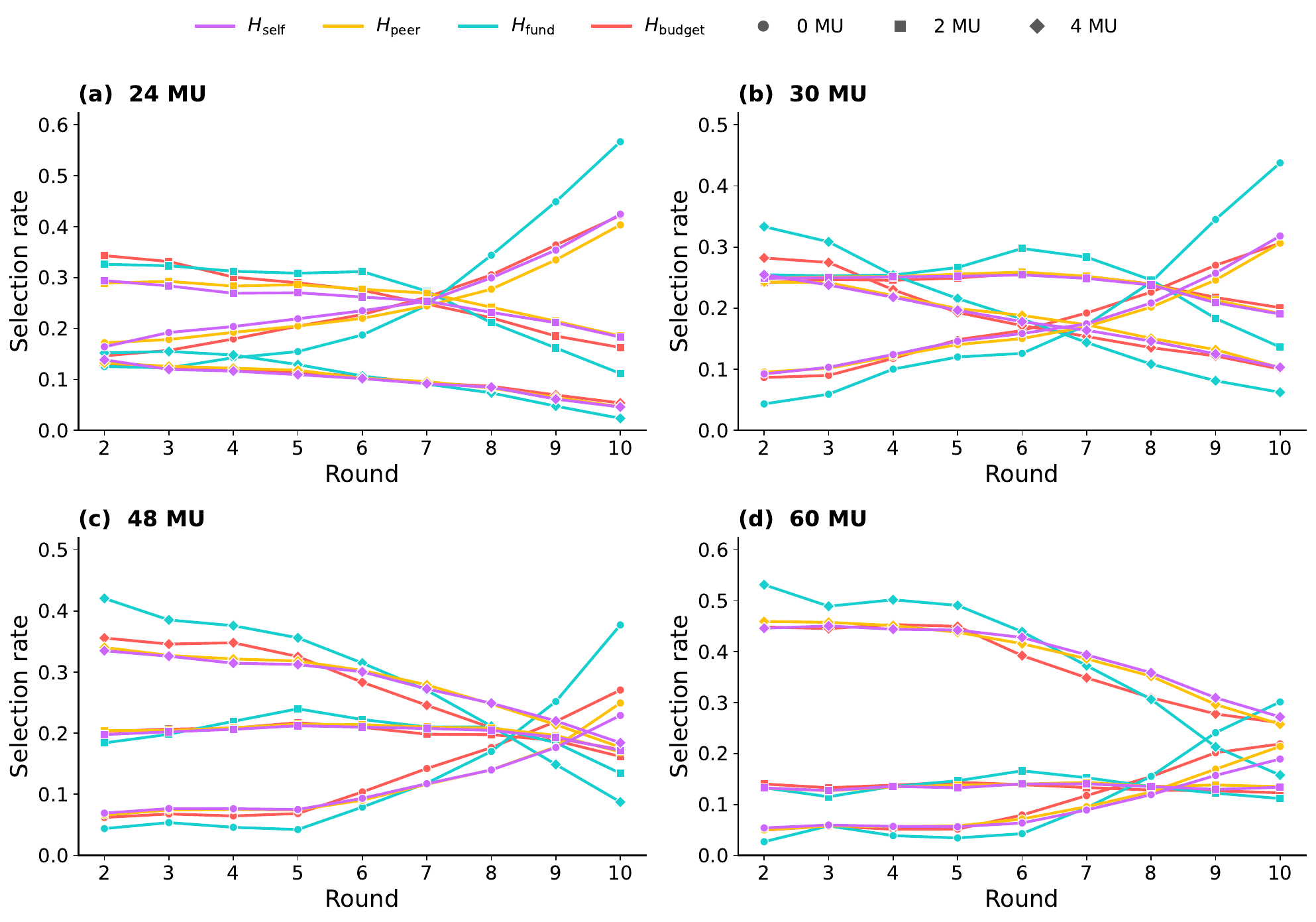}
\caption{Rule-selection dynamics in successful games, resolved by endowment level. Panels show disadvantaged agents under (a)~24~MU (L) and (b)~30~MU (H), and advantaged participants under (c)~48~MU (L) and (d)~60~MU (H). Each line represents the proportion of occasions on which a rule's recommendation was selected as the executed contribution in a given round. Colours identify the heuristic, while markers denote contribution levels (circle, square, and diamond correspond to 0, 2, and 4~MU, respectively). Rates are normalised by round and endowment and computed over $N_\omega = 10\,000$ simulated games per configuration.}
\label{fig:mechanisms}
\end{figure*}

\begin{figure*}[tbp]
\centering
\includegraphics[width=0.8\textwidth]{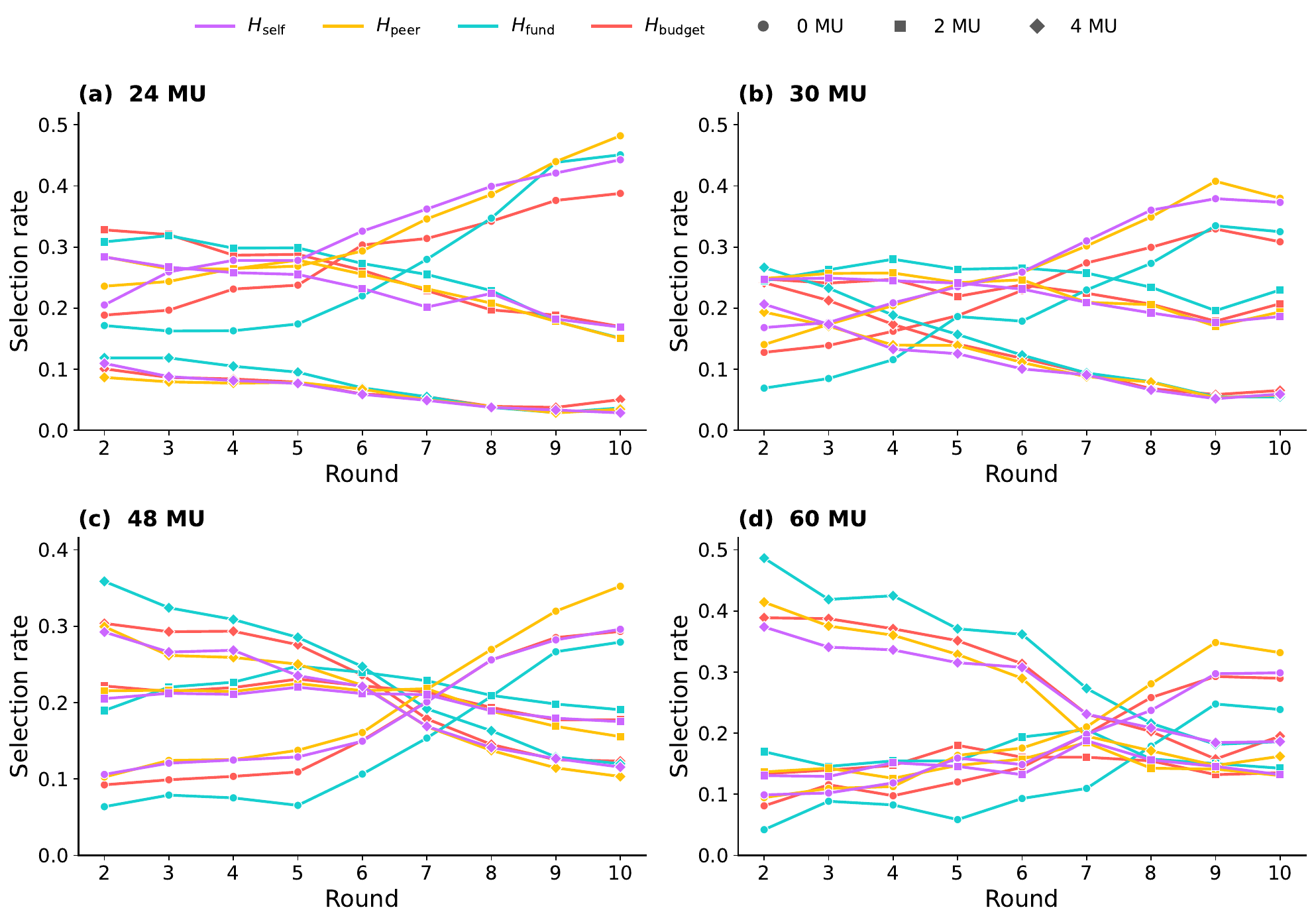}
\caption{Rule-selection dynamics in unsuccessful games, resolved by endowment level. Panels and encoding as in Fig.~\ref{fig:mechanisms}. From the middle rounds onward, zero contribution becomes the dominant action at every endowment level, and \Hpeer{} is its single largest driver by the final round.}
\label{fig:mechanisms_fail}
\end{figure*}

Having established that the EHE method can reproduce the aggregate empirical patterns, we deploy it at scale, simulating $N_\omega = 10\,000$ games per treatment, to examine which heuristics are most strongly associated with each executed contribution and how these associations evolve over time. For every agent decision, we record which heuristics proposed the executed contribution. Figure~\ref{fig:mechanisms} and Figure~\ref{fig:mechanisms_fail} resolve these dynamics separately for the four endowment levels (24, 30, 48, and 60~MU) and for successful and unsuccessful games respectively, allowing us to compare the more- and less-exposed participants across the two unequal configurations. Greater methodological detail on the same analysis is provided in Ref. \citep{sadurni2026emergent}.

Firstly, analysing the successful games (Fig.~\ref{fig:mechanisms}), under the minority disadvantaged distribution (L), the more exposed and the less exposed follow visibly different patterns. Agents endowed with 24~MU open the game contributing 2~MU, a restrained but cooperative effort driven predominantly by \Hbudget{}: their limited resources (or higher vulnerability) make budget depletion the binding concern from the start. As rounds advance, the early two-tier structure dissolves into a three-state system, and by the final rounds zero contribution becomes the most selected action, now strongly associated with \Hfund{}, as agents either withhold once the goal is within reach or simply exhaust their budget. The 48~MU majority behaves differently from round one: 4~MU contributions appear frequently and are driven mainly by \Hfund{}, reflecting the capacity to contribute early, with late-game zeros governed by a competition between \Hfund{} and \Hbudget{} as attention pivots from collective progress to payoff preservation.

Under majority disadvantaged distribution (H), the same building blocks assemble into a more polarised regime. The two 60~MU agents invest heavily up front, with 4~MU contributions dominated by \Hfund{} in the early rounds, followed by a sharper late shift toward zero as protective logic takes over. The 30~MU majority resembles the 48~MU class of L in its early uncertainty between 2 and 4~MU, but converges to zero as the fund approaches the target for the same reasons as the poorest agents in L. The net effect is the earlier goal attainment observed empirically: a majority with much to gain, tracking the fund, pushes the group over the threshold sooner, while the rich minority's early generosity accelerates rather than anchors the trajectory. This advantaged-class pattern, high early \Hfund{}-driven contribution giving way to protective withdrawal, is the clearest signal in the successful-game panels of Fig.~\ref{fig:mechanisms}.

The dynamics of unsuccessful games differ markedly and expose a vulnerability of social reasoning (Fig.~\ref{fig:mechanisms_fail}). From mid-game onward, zero becomes the overwhelmingly dominant contribution across all endowment groups, and it is not driven by \Hfund{} or \Hbudget{} but by \Hpeer{} and \Hself{}. Agents who reason by responding to others systematically opt out because they observe peers withholding. This pattern is consistent with conditional cooperation operating in reverse: around half of participants in public-goods settings adjust their own contribution to match what they see others contribute \citep{fischbacher2001}, which sustains cooperation while contributions are visible and high, and dismantles it just as efficiently once they are visible and low. What normally arrests that slide is the possibility of sanctioning those who withhold; where no such mechanism exists, contribution norms fail to stabilise and groups drift towards free-riding \citep{reubenriedl2013}. Our design has no sanctioning option, which is why the drift, once started, has nothing to stop it; once an agent has contributed zero, the own-history heuristic makes another zero the most likely continuation \citep{sadurní2026method}. Under the plurality rule these two heuristics then dominate the vote, crowding out the goal-tracking and budget logics.

Figure~\ref{fig:mechanisms_fail} makes this visible at every endowment level: from the middle rounds onward, \Hpeer{} becomes the single largest driver of zero contribution, ahead of the other three rules at all four endowments by the final round. The contrast with successful games is not that fund-tracking disappears, but that its weight moves to a different action. In successful games \Hfund{} drives the early 4~MU contributions of the less exposed (Fig.~\ref{fig:mechanisms}c and~d); in unsuccessful ones the same rule ends up selecting zero, because a fund that is visibly short of its target no longer recommends contributing, the opposite of the successful-game trajectory in the upper panels. The result is a self-reinforcing cascade: when no one contributes, those who reason socially also withdraw, accelerating collective failure. Prosocial reasoning, paradoxically, propagates defection under visible non-cooperation. In the method, failure is already visible in the middle rounds, in the shift of the selected rules rather than in a sudden collapse at the end. This divergence is indeed visible directly in the raw contributions, independent of the model: eventually-successful games had already banked $+12.6$~MU more by round~3 than the three games that went on to fail (permutation $p = 0.003$; indicative given the small failure count), and this early lead carries no information about how unequal the eventual success will be (Spearman, $\rho = 0.03$, $p = 0.78$; Supplementary S8).

This synthesis reveals two distinct cooperative regimes. In L, cooperation is carried by a fund-tracking majority of relatively wealthy agents with a budget-constrained poor minority adapting at the margin; inequality growth is contained because the majority can afford proportional effort. In H, cooperation is carried by a fund-tracking disadvantaged majority whose proportional sacrifice is structurally larger, with a rich minority front-loading and then protecting; the target is reached earlier and the residual inequality is the largest in the experiment. This pattern contrasts with the classical expectation. In the standard account of collective action, a small group with a large individual stake absorbs the cost of providing the public good while the larger, poorer group free-rides \citep{olson1965}. Here the group that drives provision is the majority with least to give and most to lose from inaction, and it does so precisely because its exposure, not its wealth, is what is at stake. 

\section{When vulnerability changes faster than behaviour: policy scenarios}
\label{sec:generative}

\begin{figure*}[tbp]
\centering
\includegraphics[width=\textwidth]{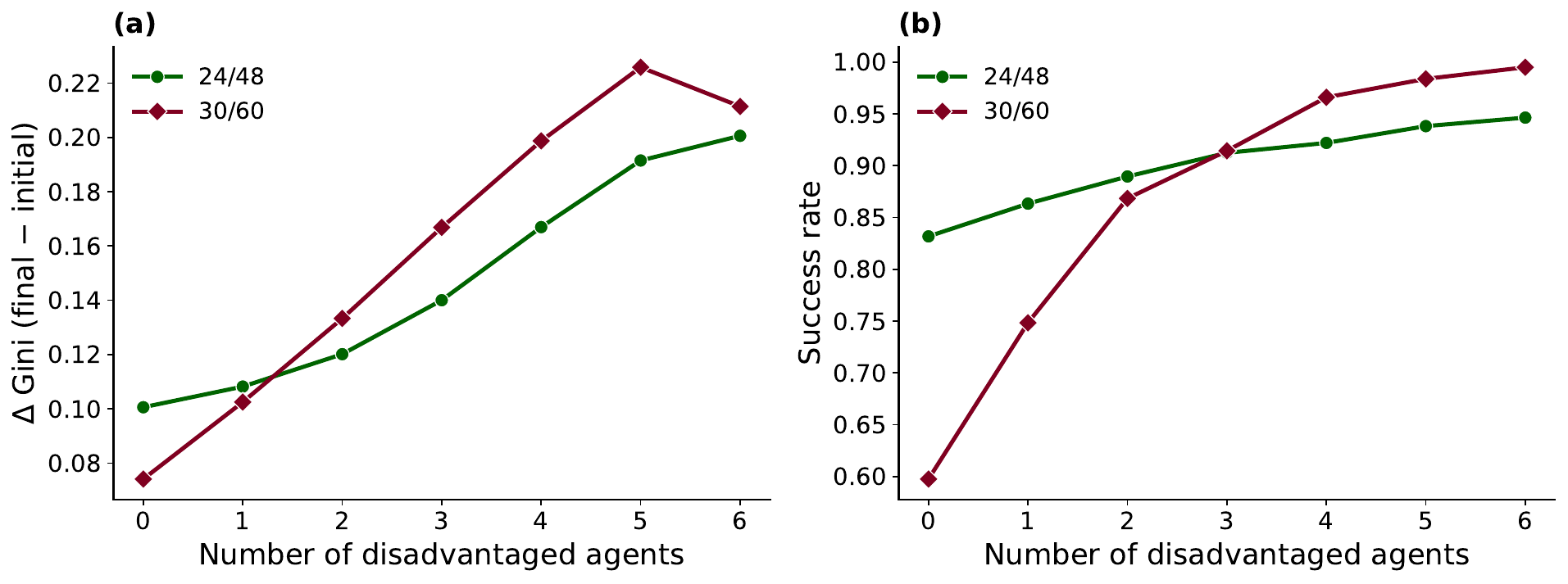}
\caption{Distribution gradient (5\,000 games per cell). Scale-free outcomes as a function of the number of disadvantaged agents, for the 24/48 (L, minority disadvantaged) and 30/60 (H, majority disadvantaged) endowment pairs. (a)~Change in Gini coefficient (final minus initial), which increases with the number of disadvantaged agents for both pairs and remains higher for H than for L across most of the gradient. (b)~Success rate, which separates by endowment pair at the extremes and crosses near three exposed participants.}
\label{fig:gradient}
\end{figure*}

Urban policies can alter the distribution of environmental disadvantage by changing who is exposed and to what extent \citep{Jang2026}. Yet behavioural responses may adapt more slowly than urban conditions. As environmental policies reshape air quality, mobility patterns, and urban environments, the distribution of environmental disadvantage can change long before the behavioural responses formed under previous conditions \citep{Jones2026,thomas2016,Borowska2026}. This creates a potential mismatch between changing urban conditions and the cooperative dynamics through which residents respond to them.

Our experiment, however, observes only two specific configurations of disadvantage: a minority disadvantaged distribution (L) and a majority disadvantaged distribution (H), each characterised by a fixed 1:2 endowment gap. The EHE method allows us to move beyond these observed cases by recombining the estimated conditional-probability matrices into distributions that were never played experimentally. In this way, we explore how collective outcomes evolve as environmental disadvantage is redistributed across the population while behavioural responses remain unchanged. To avoid systematic biases associated with differences in total wealth, both simulation designs retain the experimental rule that the collective target equals half of the group's total endowment. We simulate all seven possible distributions, from zero to six disadvantaged agents, for each endowment pair (24/48 for the minority disadvantaged distribution, L; 30/60 for the majority disadvantaged distribution, H), with 5\,000 games per cell (Fig.~\ref{fig:gradient}). The resulting gradient is best interpreted as a trajectory rather than as a set of independent points. Moving along the gradient changes the number of disadvantaged agents while preserving the behavioural responses estimated from the experiment. Moving from right to left corresponds to successful policies that reduce the size of the disadvantaged population, whereas moving from left to right corresponds to environmental deterioration that expands it.

Two patterns emerge. First, inequality growth tracks the distribution of disadvantage quite closely (Fig.~\ref{fig:gradient}a). As the number of disadvantaged agents increases, the change in Gini rises almost monotonically for both endowment pairs. Reducing disadvantage therefore lowers the redistributive cost of collective action, whereas expanding disadvantage increases it. Except when none or only one agent is disadvantaged, the minority disadvantaged distribution (24/48; L) systematically produces lower inequality growth than the majority disadvantaged distribution (30/60; H). The only departure from the overall upward trend occurs at the fully homogeneous endpoint of the 30/60 pair, where inequality growth decreases slightly. The response to small departures from the empirically calibrated distributions is also asymmetric. Around the empirically calibrated minority disadvantaged distribution (L; 24/48; two disadvantaged agents), increasing the number of disadvantaged agents by one produces a larger change in inequality than reducing it by one. By contrast, equivalent one-step departures from the majority disadvantaged distribution (H; 30/60; four disadvantaged agents) generate changes of comparable magnitude in either direction. Inequality is therefore more sensitive to compositional changes when environmental disadvantage is concentrated in a minority than when it is widespread. This suggests that the redistributive consequences of policy interventions depend not only on the size of the disadvantaged population but also on the distribution from which the transition begins.

Second, success rates exhibit a more complex relationship with disadvantage composition (Fig.~\ref{fig:gradient}b). When successful policies reduce the number of disadvantaged agents, the 24/48 pair, calibrated from the empirically observed minority disadvantaged distribution (L), succeeds significantly more often than the 30/60 pair, calibrated from the majority disadvantaged distribution (H) (0.83 versus 0.60 when no agent is disadvantaged). The two curves converge and cross near three disadvantaged agents (0.912 against 0.914; virtually identical), after which the 30/60 pair becomes slightly more successful. Part of this pattern reflects feasibility constraints: under the 4~MU per round cap, the fraction of the target that can be reached differs between the two endowment pairs, and both eventually converge to the same ceiling when all agents occupy the disadvantaged position. Feasibility alone, however, does not explain the reversal. At four disadvantaged agents, the 30/60 configuration remains nominally more demanding by this measure, yet already achieves higher success rates. The crossing therefore reflects not only budget arithmetic but also the behavioural responses embedded in the calibrated heuristics. Overall, the 24/48 pair (calibrated from the minority disadvantaged distribution) remains relatively stable, with success rates ranging from 0.83 to 0.95 across the full gradient. In contrast, the 30/60 pair (calibrated from the majority disadvantaged distribution) spans a much wider range, from 0.60 to nearly 1. 

Collective success is therefore substantially more sensitive to compositional changes when behavioural responses are calibrated from the empirically observed majority disadvantaged distribution than from the minority disadvantaged one. Policies that reduce the disadvantaged population may become less effective when behavioural responses remain adapted to conditions of widespread disadvantage. Conversely, behavioural responses calibrated under minority disadvantage remain comparatively robust as disadvantage becomes more widespread. More generally, the simulations suggest that environmental conditions and behavioural adaptation need not evolve at the same pace, creating asymmetric effects on collective performance as cities move between alternative distributions of environmental disadvantage.

\section{Discussion}
\label{sec:discussion}

Urban environmental transitions increasingly redistribute environmental burdens and benefits across populations. Yet both research and policy tend to describe inequality through aggregate indicators such as average exposure, average deprivation, or average vulnerability. Our results suggest that this distinction matters. Environmental disadvantage is not simply a contextual condition within which collective action takes place. Rather, the way disadvantage is distributed across a population shapes the social organisation of cooperation itself. This observation reinforces recent calls to place vulnerability and environmental justice at the centre of urban resilience and climate governance rather than treating them as secondary consequences of environmental change \citep{schlosberg2013,shi2016,Moreno2016,Anguelovski2023,Meerow2016,Zografos2020,Satorras2020,Jang2026}. 

From this perspective, the main implication of the study is that environmental inequality cannot be understood solely as a matter of magnitude. Minority and majority disadvantaged populations are not simply weaker or stronger versions of the same collective-action problem. Different distributions generate different pathways towards collective outcomes. A practical implication is that no single summary statistic of neighbourhood inequality is sufficient to anticipate collective dynamics. Redistribution, mobilisation, and collective success respond to different aspects of environmental disadvantage and therefore cannot be inferred from average exposure or average deprivation alone \citep{Meerow2016,Zografos2020,Satorras2020,Jang2026}. 

The behavioural interpretation provided by the EHE method suggests that these differences emerge from distinct cooperative regimes rather than differences in aggregate willingness to cooperate. The framework reveals behavioural structures that are difficult to infer from aggregate outcomes alone. Under minority disadvantage, cooperation is sustained by a fund-tracking affluent majority combined with a budget-constrained disadvantaged minority. Under majority disadvantage, cooperation depends more heavily on a fund-tracking disadvantaged majority while the affluent minority contributes proportionally less. The resulting differences are therefore not simply distributive outcomes but reflect alternative social organisations of collective effort. 

The EHE method also highlights the limits of simplified behavioural representations. Its systematic underestimation of final inequality indicates that some processes contributing to redistributive outcomes are not fully captured by the four calibrated heuristics. Nevertheless, the method reproduces the principal cooperative structures observed in the experiment and provides a mechanism-based way of exploring conditions that were never directly observed.

Although the experiment is grounded in Barcelona, the two distributions can be interpreted as stylised urban conditions rather than merely experimental treatments. Some cities are characterised by environmental burdens concentrated in a relatively small number of neighbourhoods, whereas others exhibit more widespread exposure across large segments of the population. Contemporary European and North American cities contain examples of both patterns \citep{Chambliss2021,Wang2023NO2,Liu2023Spatial}. Under this interpretation, cities facing similar average environmental conditions may nevertheless experience very different collective dynamics depending on how environmental disadvantage is distributed across residents.
The distribution of environmental disadvantage should therefore be treated as a governance variable in its own right rather than as a derivative of overall inequality.

The Barcelona Superblock programme illustrates the scale of what is at stake. Environmental improvements may be substantial, yet their distributive consequences depend critically on how broadly benefits are shared and whether previously disadvantaged residents remain the principal beneficiaries, allowing transitions to succeed environmentally while generating new inequalities \citep{mueller2020,Perez2025}. Similar concerns have been identified in the literature on environmental gentrification and displacement \citep{anguelovski2018,Zografos2020,Anguelovski2023}. The implication is not that cities should prioritise one distribution over another, but that environmental interventions should be evaluated in relation to the distributions they create as well as the environmental improvements they deliver.

The distinction between successful and unsuccessful trajectories also carries practical implications. Divergence emerges well before final outcomes become observable. In unsuccessful groups, attention gradually shifts away from collective progress towards perceived non-compliance by others. Because these dynamics appear in observable indicators such as contribution trajectories, fund accumulation, and emerging inequalities, they may provide practical early-warning signals for participatory environmental programmes. Monitoring collective engagement during implementation may therefore be as important as evaluating environmental outcomes after implementation. These behavioural signals may be as informative as traditional environmental indicators because they reveal emerging coordination problems before policy targets are missed. This point is particularly relevant given that only a small fraction of evaluated air-quality interventions explicitly consider health-equity outcomes \citep{wang2016}. 

The results further contribute to current debates on participatory climate governance. Existing work on climate assemblies, citizens’ juries and other deliberative climate processes emphasises institutional mandate, implementation capacity and political commitment as key determinants of impact \citep{Wells2021,Pfeffer2024,Moseley2025}.  Recommendations that fall outside institutional competence are less likely to influence policy, and participatory outputs are frequently implemented selectively according to feasibility and political support \citep{Font2018}. Sustained pressure from citizens and civil society can push authorities to convene participatory processes, broaden their remit and commit to acting on their outcomes \citep{Falanga2025,Huttunen2024}. Our findings speak to this bottom-up route. Although our experiment did not examine deliberative institutions directly, it shows that citizens’ willingness to act collectively depends strongly on how environmental disadvantage is distributed across the affected population. If the collective pressure that creates mandates depends on how vulnerability is distributed, then that distribution shapes not only how participatory processes work, but whether they are established in the first place.

The virtual policy experiments point to a related challenge. Environmental interventions can redistribute vulnerability more rapidly than behavioural responses adapt. Successful environmental policies may therefore alter the social conditions under which cooperative routines originally emerged. The resulting mismatch can generate temporary asymmetries in collective performance as cities move between different distributions of environmental disadvantage. Rather than treating behavioural adaptation as automatic, urban transitions may need to be understood as processes in which environmental change and behavioural change evolve on different timescales. This interpretation resonates with research showing that habits and behavioural routines often persist after the environmental contexts that originally sustained them have changed \citep{thomas2016,Jones2026}.

Finally, the citizen science design enabled exposure measurement, public engagement, collective reflection, and behavioural experimentation to occur within a single process. This combination is difficult to achieve using conventional observational datasets. Citizen science therefore contributed not only environmental data but also a setting in which residents could collectively interpret and respond to unequal environmental conditions. Citizen science data alone, however, are insufficient to explain how environmental disadvantage translates into collective outcomes. The EHE framework provides a bridge between observed decisions and broader collective dynamics, allowing mechanisms and policy scenarios to be explored beyond the conditions directly observed. By reconstructing collective behaviour from empirically calibrated decision rules, it becomes possible to interpret the mechanisms underlying observed cooperative regimes and to explore policy scenarios that were never directly observed. In this sense, citizen science, behavioural experimentation, and data-driven modelling should be understood as complementary \citep{Perello2021Data,Perello2021Methods,Perello2022SMet,perello2024citizen} rather than alternative approaches to understanding urban environmental transitions.

\subsection{Limitations}

Several limitations constrain the conclusions that can be drawn from this study. First, the setting is necessarily stylised. Endowments were derived from environmental exposure but do not directly measure participants' actual exposure, socio-economic position, or vulnerability, and a ten-round game cannot reproduce the timescale over which environmental policies unfold. The experiment should therefore be interpreted as an abstraction of collective action under unequal environmental conditions rather than as a direct representation of urban decision-making. Second, because environmental exposure and endowments are linked by design, their independent effects on behaviour cannot be disentangled. Lower endowments represent greater environmental disadvantage, but they should not be interpreted as proxies for participants' actual income or socio-economic status. Third, the EHE framework estimates conditional-probability matrices by pooling observations across rounds. This assumes that participants facing the same decision context respond similarly regardless of when it occurs in the game. Round-specific estimation would relax this assumption, but would require substantially larger datasets than those currently available. Likewise, our summary of pacing relies on the round at which the target is reached, reducing an entire contribution trajectory to a single indicator. Future work could develop richer measures that capture the temporal structure of mobilisation more directly. Finally, the policy scenarios explored assume that behavioural responses associated with a given endowment remain unchanged when the surrounding distribution of disadvantage changes. This assumption is precisely what makes the scenarios informative, since it represents the possibility that vulnerability may change faster than behaviour. However, the present experiment cannot test this directly because each endowment level appears in only one empirical distribution. The policy scenarios should therefore be interpreted as model-based extrapolations and generative hypotheses rather than direct empirical findings. Experiments that vary the distribution of disadvantage while holding endowment gaps constant provide a natural next step for testing these predictions.

\section{Conclusion}
\label{sec:conclusion}

This study shows that the consequences of environmental inequality depend on how environmental disadvantage is distributed across a population. Using a citizen science collective-risk experiment grounded in urban air-pollution inequalities in Barcelona, we find that minority and majority disadvantaged distributions generate different mobilisation dynamics and markedly different redistributive outcomes. Although groups almost always achieve the collective target, majority disadvantaged distributions reach it more rapidly and leave behind substantially higher levels of inequality. The Empirical Heuristic-Ensemble method helps explain these differences. The analysis reveals distinct combinations of behavioural drivers underlying the two unequal configurations. Under minority disadvantage, cooperation is associated with a fund-tracking affluent majority and a budget-constrained disadvantaged minority, producing comparatively homogeneous behaviour and lower inequality growth. Under majority disadvantage, cooperation relies on a fund-tracking disadvantaged majority while advantaged participants contribute less, resulting in faster mobilisation and greater inequality. These are not simply different levels of cooperation but distinct cooperative regimes. Building on these empirically calibrated behavioural responses, the virtual policy experiments show that changing the distribution of environmental disadvantage can have asymmetric effects on collective outcomes. Small redistributions of disadvantage generate unequal changes in inequality, and collective success becomes particularly sensitive when behaviours calibrated under widespread disadvantage are applied to environments in which disadvantage has become less common. More broadly, our results suggest that urban environmental transitions involve more than reducing pollution levels. They also redistribute environmental advantages and disadvantages across populations, thereby reshaping the conditions under which collective action takes place. Understanding how environmental disadvantage is distributed, which behavioural regimes emerge from those distributions, and how those regimes respond to changing urban conditions is therefore central to human-centred approaches to urban resilience, collective action, and environmental governance.

\section*{Data and code availability}

The experimental dataset is documented in a companion data article \cite{sadurní2026cdata} and deposited in a public repository \cite{vicens2018xairedata}. Simulation and analysis code, including the notebooks generating every figure and table, is available \cite{diaz2026code}.

\section*{CRediT authorship contribution statement}

{\bf M. Sadurní:} Conceptualization, Methodology, Software, Validation, Formal analysis, Investigation, Data Curation, Writing - Original Draft, Writing - Review \& Editing, Visualization. {\bf M.F. Díaz:} Methodology, Software, Validation, Formal analysis, Data Curation, Writing - Original Draft, Writing - Review \& Editing, Visualization. {\bf J. Vicens:} Conceptualization, Methodology, Software, Validation, Investigation, Data Curation, Writing - Original Draft, Writing - Review \& Editing. {\bf M. Montero:} Conceptualization, Methodology, Investigation, Resources, Writing - Review \& Editing, Supervision, Project administration, Funding acquisition. {\bf J. Perelló:} Conceptualization, Methodology, Investigation, Resources, Data Curation, Writing - Original Draft, Writing - Review \& Editing, Supervision, Project administration, Funding acquisition.

\section*{Acknowledgements}

The initiative was conceived as part of City Station, a temporary environmental health space designed to promote collaborative research and public engagement with science. This space was embedded within the “After the End of the World” exhibition at the Centre de Cultura Contemporània de Barcelona (CCCB), highlighting the intersection between science, culture, and civic action. The \textit{monitoring} campaign for air quality \textit{xAire} was made possible with the support of DKV  and 4sfera Innova, and in collaboration with Mobile Week Barcelona, the Barcelona Institute of Global Health (ISGlobal), Mapping for Change and OpenSystems of the University of Barcelona. We thank all the volunteers for their participation. We also thank the collaboration of RUN Design, Domestic Data Streamers, Centre de Cultura Contempor\`ania de Barcelona, and Barcelona City Council. We also thank the collaboration of Anna Broll, Mario Corea, Diana Escobar, Guillermo Espada, Ferran Espanyol, Nadala Fern\'andez, Miquel Nogu\'es and Elisenda Poch. The study was partially supported by MICIU/AEI/ 10.13039/501100011033, grant number PID2019-106811GB-C33 [JV, MM and JP]; by MICIU/AEI/10.13039/501100011033 and by ``ESF Investing in your future'', grant number PRE2020-093266 [MS]; by MICIU/AEI/ 10.13039/501100011033 and by “ERDF/EU”, grant numbers PID2022-140757NB-I00 and PID2025-171705NB-I00 [MS, MFD, MM and JP]. We also acknowledge the support of Generalitat de Catalunya through Complexity Lab Barcelona, grant numbers 2021 SGR 00856 and 2025 SGR 00590  [MS, MFD, MM and JP].

\section*{Declaration of Generative AI and AI-assisted technologies.}

During the preparation of this work the authors used Claude (Anthropic) to improve the language, grammar, and clarity of the manuscript. All scientific content, methodological decisions, analyses, and conclusions were conceived and primarily written by the authors. After using this tool, the authors reviewed and edited the content as needed and take full responsibility for the content of the publication.

\bibliographystyle{model1-num-names}
\bibliography{references}

\appendix

\newcommand{\mapin}{\curvearrowleft}
\newcommand{\mapout}{\curvearrowright}
\newcommand{\mapins}{\circlearrowright}
\renewcommand{\figurename}{Figure}
\renewcommand{\tablename}{Table}
\renewcommand{\thefigure}{S\arabic{figure}}
\renewcommand{\thetable}{S\arabic{table}}
\renewcommand{\thesection}{S\arabic{section}}
\renewcommand{\theequation}{\arabic{equation}}
\setcounter{table}{0}

\section*{Supplementary Material}

\section{Endorsement of the proportional-fairness norm}
\label{sm:survey-fairness}

In the manuscript we adopt  relative fairness (i.e., each participant should contribute half their initial endowment) from prior literature, as an analytical benchmark, without testing whether participants endorse that norm themselves. Item pr4 ("the contributions of each participant should be proportional to their capital: the richest should contribute more and the poorest should contribute less'') asks exactly this (Table \ref{tab:survey-fairness-dist}). 

\begin{table}[tbp]
  \centering
  \caption{Distribution of responses to the proportional-fairness item (item
    pr4, 1~=~totally disagree to 5~=~totally agree).}
  \label{tab:survey-fairness-dist}
  \begin{tabular}{lcc}
    \toprule
    Response & $n$ & \%\\
    \midrule
    1 -- Totally disagree & 21  & $4.7$\\
    2 -- Disagree          & 13  & $2.9$\\
    3 -- Neutral            & 45  & $10.1$\\
    4 -- Agree              & 144 & $32.4$\\
    5 -- Totally agree      & 221 & $49.8$\\
    \midrule
    Total & 444 & $100.0$\\
    \bottomrule
  \end{tabular}
\end{table}

\begin{table}[tbp]
  \centering
  \caption{Endorsement of the proportional-fairness norm (pr4): Spearman
    rank correlations with initial endowment and with own proportional
    effort.}
  \label{tab:survey-fairness-corr}
  \begin{tabular}{lccc}
    \toprule
    Comparison & $n$ & $\rho$ & $p$\\
    \midrule
    Endowment vs.\ pr4 endorsement          & 444 & $-0.034$ & $0.476$\\
    pr4 endorsement vs.\ own  \\ proportional effort & 444 & $-0.023$ & $0.635$ \\
    \bottomrule
  \end{tabular}
\end{table}

\begin{table}[tbp]
  \centering
  \caption{Endorsement of the proportional-fairness norm (item pr4, 1~=~totally
    disagree to 5~=~totally agree) by initial endowment.}
  \label{tab:survey-fairness}
  \begin{tabular}{lc}
    \toprule
    Initial endowment (MU) & Mean agreement (1--5)\\
    \midrule
    24 & $4.39$\\
    30 & $4.21$\\
    40 & $3.70$\\
    48 & $4.25$\\
    60 & $4.15$\\
    \bottomrule
  \end{tabular}
\end{table}

We test, with Spearman correlations, (a) whether endorsement of the norm itself varies with a participant's own endowment and (b) whether stronger endorsement predicts more proportional effort in the game just played (a post-game item, so this checks consistency between stated norm and revealed behaviour).

Neither relationship is significant (Table \ref{tab:survey-fairness-corr}). Endorsement of proportional fairness does not vary meaningfully with endowment ($\rho = -0.034$, $p = 0.476$): mean agreement on the five-point scale ranges narrowly from $3.70$ to $4.39$ across the five endowment levels (Table \ref{tab:survey-fairness}), with no monotonic pattern by wealth. Nor does endorsement predict a participant's own proportional effort ($\rho = -0.023$, $p = 0.635$). The norm the manuscript assumes as an analytical benchmark is, in this data, endorsed at essentially the same rate regardless of endowment or of how closely a participant actually followed it: the divergence the manuscript documents between the proportional-fairness benchmark and actual behaviour (Figure~2) is a behavioural divergence, not a difference in stated belief. Under-contribution by wealthier participants is therefore not because they reject the norm they are held to. They endorse it as strongly as everyone else, and simply do not act on it.

\section{Regression of round-level proportional effort}
\label{sm:effort-regression}

We examined whether participants' proportional effort varied with initial endowment and round number. The analysis includes 4,440 decisions from 444 participants in 74 successful games (10 rounds per participant). We estimated an ordinary least squares (OLS) regression with clustered standard errors (SE) at the game level (74 clusters) to account for the dependence between observations within games and repeated decisions by the same participants. Using proportional rather than absolute contributions allows us to distinguish individual effort from the greater capacity of participants with larger endowments to contribute higher amounts.

Proportional effort declined significantly with both initial endowment ($\beta=-0.000934$ per MU, $p=4\times10^{-35}$) and round number ($\beta=-0.005919$ per round, $p=2\times10^{-55}$). The endowment coefficient implies that participants starting with 60 MU contribute 3.36 percentage points less of their endowment per round than those starting with 24 MU. Adding treatment as a fixed effect revealed no detectable differences in mean effort at a given endowment and round between either unequal treatment and Equal (H: $p=0.80$; L: $p=0.54$). Furthermore, the estimated endowment slopes in L and H did not differ significantly ($-0.00105$ and $-0.00089$ per MU, respectively; $p=0.37$). 

As a robustness check, we fitted a linear mixed-effects model with random intercepts for games and for participants, estimated by restricted maximum likelihood (REML). It produced the same endowment and round slopes as the OLS regression. The game-level variance was essentially zero, and differences between participants accounted for about 11\% of the total variance. With treatment added
as a fixed effect (Table \ref{tab:effort-mixed}), neither unequal treatment differed from Equal (H: $p = 0.746$; L: $p = 0.451$), in line with the clustered OLS estimates.

\section{Within-class variability in proportional effort}
\label{sm:within-class-variability}

\begin{table*}[tbp]
  \centering
  \caption{Mixed-effects regression of round-level proportional effort on treatment, initial endowment and round, with random intercepts for games and participants, estimated by REML ($n = 4{,}440$ decisions; 444 participants; 74 games). Treatment E is the reference category.}
  \label{tab:effort-mixed}
  \begin{tabular}{lccc}
    \toprule
    Predictor & Coefficient & SE & $p$-value \\
    \midrule
    Intercept              & $0.129242$  & $0.004518$ & $< 0.001$ \\
    Treatment H (vs.\ E)   & $0.001156$  & $0.003576$ & $0.746$ \\
    Treatment L (vs.\ E)   & $-0.002775$ & $0.003680$ & $0.451$ \\
    Initial endowment (MU) & $-0.000934$ & $0.000069$ & $< 0.001$ \\
    Round                  & $-0.005919$ & $0.000205$ & $< 0.001$ \\
    \midrule
    \multicolumn{4}{l}{Random-intercept variance} \\
    \midrule
    Game        & \multicolumn{3}{l}{$\approx 0$} \\
    Participant & \multicolumn{3}{l}{$1.9\times10^{-4}$} \\
    Residual    & \multicolumn{3}{l}{$1.5\times10^{-3}$} \\
    \bottomrule
  \end{tabular}

\end{table*}

\begin{table*}[tbp]
  \centering
  \caption{Dispersion of proportional effort (cumulative contribution divided by initial endowment, one observation per participant) by endowment class within each unequal treatment, successful games only. Levene's test compares the disadvantaged and advantaged class within each treatment.}
  \label{tab:within-class-variability}
  \begin{tabular}{llccccc}
    \toprule
    Treatment & Endowment class (MU) & $n$ & Mean & Variance & SD & IQR\\
    \midrule
    Unequal-L  & Disadvantaged (24) & 54  & $0.733$ & $0.0502$ & $0.224$ & $0.33$ \\
                 & Advantaged (48)    & 108 & $0.482$ & $0.0172$ & $0.131$ & $0.17$ \\
    \addlinespace
    Unequal-H & Disadvantaged (30) & 168 & $0.694$ & $0.0471$ & $0.217$ & $0.33$ \\
                 & Advantaged (60)    & 84  & $0.427$ & $0.0155$ & $0.124$ & $0.14$ \\
    \bottomrule
  \end{tabular}

\end{table*}

We test how inequality is amplified not only between wealth brackets but within the disadvantaged categories themselves using  Levene's test for equality of variances, which compares the dispersion of two groups from their median-centred absolute deviations. Within each unequal treatment, we compare the disadvantaged and advantaged endowment classes on the same outcome: each participant's cumulative contribution over the full game as a proportion of their initial endowment, computed once per participant among the successful games.

Levene's test rejects equal variances in both unequal treatments at $p < 0.0001$ (Table \ref{tab:within-class-variability}): the variance of proportional effort among disadvantaged players is roughly three times that of advantaged players, both in Unequal-L ($0.0502$ versus $0.0172$, a $2.91 \times$ ratio) and in Unequal-H ($0.0471$ versus $0.0155$, a $3.05 \times$ ratio). This confirms that the disadvantaged class is not only more generous on average and more dispersed in proportional effort. Some disadvantaged participants sacrifice nearly all of their capital (contributions approaching $100\%$ of endowment), while others under the same initial endowment contribute close to the median advantaged-class level; the advantaged class, in contrast, clusters more tightly in proportional terms around a lower proportional effort in both treatments (interquartile ranges (IQR) of $0.17$ and $0.14$, versus $0.33$ and $0.33$ for the disadvantaged class in Unequal-L and Unequal-H respectively).

\section{Permutation test for differences in inequality across unequal treatments}\label{sm:perm-gini}

To complement the descriptive comparison of final inequality between the two unequal treatments (Table~1 of the main text), we test the difference in mean game-level final Gini coefficients between minority disadvantage (L) and majority disadvantage (H) treatments with a permutation test. The game is the independent unit of analysis: the six players in a game draw on a common fund and observe one another's contributions, so their final endowments are not independent, whereas different games involve disjoint groups run in separate sessions. A permutation test requires no distributional assumptions, which suits the small, non-normal samples compared here.

We use the six-player games that reached the target, as in Table~2: all $27$ L games and $42$ of the $44$ H games (the two unsuccessful H games are excluded). For each game $g$ we compute the Gini coefficient of the six final endowments. This gives one value per game, $69$ values in total. The test statistic is the difference in mean game-level final Gini coefficients,
\begin{equation}
  \Delta \;=\; \bar{G}_{\mathrm{H}} - \bar{G}_{\mathrm{L}}
  \;=\; 0.405 - 0.291 \;=\; 0.114 ,
  \label{eq:perm-stat}
\end{equation}
where $\bar{G}_{\mathrm{L}}$ and $\bar{G}_{\mathrm{H}}$ are the means over the $27$ L and $42$ H games, respectively.

Under the null hypothesis of no treatment effect, each game's final Gini would have been the same whichever treatment label it received. Assuming games are exchangeable, the observed allocation of $27$ L and $42$ H
labels is then one of $\binom{69}{27} \approx 1.12\times10^{19}$ equally likely allocations, and $\Delta$ is one draw from the distribution of mean differences across all of them. The test asks how unusual the
observed $\Delta$ is within that distribution.

We approximate the permutation distribution by random sampling:
\begin{enumerate}
  \item Pool the $69$ game-level values $G_1,\dots,G_{69}$ into a single
        vector, discarding their treatment labels.
  \item Randomly permute the pooled vector, so that every ordering is
        equally likely. Assign the first $27$ values to L and the
        remaining $42$ to H, which keeps the group sizes of the
        experiment.
  \item Compute the difference in means for this allocation,
        $\Delta^*_b = \bar{G}^*_{\mathrm{H}} - \bar{G}^*_{\mathrm{L}}$.
  \item Repeat steps 2--3 independently $B = 20{,}000$ times, giving
        $\Delta^*_1,\dots,\Delta^*_B$.
  \item Count the allocations whose difference is at least as large in
        absolute value as the observed one, and compute the two-sided
        Monte Carlo $p$-value
        \begin{equation}
          p \;=\;
          \frac{1 + \#\{b : |\Delta_b^*| \geq |\Delta|\}}{1+B}.
          \label{eq:perm-p}
        \end{equation}
\end{enumerate}
The absolute values make the test two-sided: an allocation counts as extreme if it produces a gap of at least $0.114$ in either direction. Because allocations are sampled independently, the same allocation can in principle be drawn more than once, but with $\sim10^{19}$ possible allocations this has no practical effect.

The permutation distribution is centred near zero (mean = $-2.7·10^{-4}$) with standard deviation (SD) $0.026$; its central $95\%$ lies between $-0.052$ and $0.051$, and the largest absolute difference among the $20{,}000$
sampled allocations is $0.101$. The observed $\Delta = 0.114$ lies $4.3$ standard deviations from the centre and beyond every sampled value, so the count in Eq.~\eqref{eq:perm-p} is zero and $p = 1/20{,}001 \approx 5.0\times10^{-5}$, the smallest value attainable with $B = 20{,}000$. The observed gap in final inequality is therefore far larger than random relabelling of games produces, and, among games that reached the target, the difference between the two unequal treatments is statistically significant.

\begin{table}[tbp]
  \centering
  \caption{Mean final Gini index ($G_f$) by treatment, with 95\%
           bootstrap confidence intervals.}
  \label{tab:gf-by-treatment}
    \begin{tabular}{lccc}
      \toprule
      Treatment & $n$ games & Mean $G_f$ & 95\% bootstrap CI \\
      \midrule
      E & 5  & 0.279 & [0.188, 0.387] \\
      L & 27 & 0.291 & [0.262, 0.318] \\
      H & 42 & 0.405 & [0.375, 0.434] \\
      \bottomrule
    \end{tabular}
\end{table}

\section{Bootstrap uncertainty and inequality in the equal treatment}

The Equal treatment has 6 games (5 reached the target). A game-level bootstrap quantifies just how wide the uncertainty on this treatment really is. For each treatment, we summarise the game-level final Gini index by its mean and a 95\% confidence interval computed with a nonparametric percentile bootstrap. We use resampling since the treatments are small and unequal in size (E: \textit{n} = 5 games; L: \textit{n} = 27; H: \textit{n} = 42) and the sampling distribution of the mean cannot be assumed Gaussian. For L and H, we draw 20,000 resamples, each obtained by sampling the same number of games with replacement, and compute the mean of every resample. The reported estimate is the observed mean, and the 95\% confidence interval (CI) is given by its 2.5th and 97.5th percentiles (Table \ref{tab:gf-by-treatment}).

To check whether two treatments' estimates are mutually consistent we simply ask whether their percentile intervals overlap. This is an informal, conservative comparison: non-overlap would indicate a difference at roughly the stated level, but overlap does not establish equivalence. The interval width is governed almost entirely by sample size, the E treatment's interval is about 3.5 times wider than L's, reflecting five games versus twenty-seven rather than any real difference in between-game variability.

\section{Stated versus revealed conditional cooperation}
\label{sm:survey-cooperation}

We asked participants for a direct self-report of conditional cooperation (pr5: ``if others contribute little I should also contribute little; if others contribute a lot I should also contribute a lot'') (Table \ref{tab:survey-cooperation-dist}) which is the mechanism the EHE model's $H_\mathrm{peer}$ heuristic operationalises. We construct the \emph{revealed} counterpart of the same behaviour directly from play: for every participant and every round $k \in \{2,\dots,10\}$, we regress that participant's round-$k$ contribution on the mean round-$(k-1)$ contribution of their five co-players, controlling for initial endowment and round number, by OLS with clustered standard errors (SE) on game (74 games $\times$ 54 player-round observations $=3{,}996$) the same specification and rationale as \ref{sm:effort-regression}: the $54$ rows contributed by each game are not independent. To test whether the size of this revealed peer-tracking effect varies with how strongly a participant endorsed the conditional-cooperation item, the model includes the interaction between peers' mean contribution and the pr5 score. We centre pr5 on its sample mean ($2.29$) before forming the interaction, so that the peer coefficient is the effect for a participant with average endorsement.

Once standard errors are clustered on game, the average revealed peer-tracking
effect is positive and borderline significant (coefficient $+0.118$, SE $=0.059$
versus $0.033$ without clustering, $p = 0.047$; Table \ref{tab:survey-cooperation}):
when a participant's co-players contributed $1$~MU more on average in the
previous round, the participant contributed about $0.12$~MU more in the current round. Its strength
does not vary with stated endorsement of the conditional-cooperation item
(interaction coefficient $-0.010$, $p = 0.776$). Ignoring the clustering would
overstate the evidence for the peer effect ($p < 0.001$ without clustering) by
treating the $54$ correlated observations per game as if they were independent. 

\begin{table}[tbp]
  \centering
  \caption{Distribution of responses to the conditional-cooperation item (item
    pr5, ``if others contribute little I should also contribute little; if
    others contribute a lot I should also contribute a lot'', 1~=~totally
    disagree to 5~=~totally agree).}
  \label{tab:survey-cooperation-dist}
  \begin{tabular}{lcc}
    \toprule
    Response & $n$ & \%\\
    \midrule
    1 -- Totally disagree & 106 & $23.9$\\
    2 -- Disagree          & 178 & $40.1$\\
    3 -- Neutral            & 103 & $23.2$\\
    4 -- Agree              & 41  & $9.2$\\
    5 -- Totally agree      & 16  & $3.6$\\
    \midrule
    Total & 444 & $100.0$\\
    \bottomrule
  \end{tabular}
\end{table}

Two readings follow. First, stated conditional cooperation does not predict a
stronger empirical peer-tracking effect: participants who explicitly endorse the
norm are not distinguishable, behaviourally, from those who do not. Second, the
data show a small peer-tracking effect on average, consistent with the
model-based $H_\mathrm{peer}$ heuristic, but the evidence for it is borderline.
Both readings caution against treating either the survey item or this linear
specification as a validated individual-level measure of peer-conditioned
behaviour, as opposed to a population-average regularity.

\section{Environmental-justice belief and the excess generosity}
\label{sm:survey-justice}

The EHE method underestimates final inequality, particularly in Unequal-H, and we attribute the shortfall to ``plausibly persistent extreme generosity among the poorest participants'' that none of the four moderate heuristics can generate. 
Item pr6 (``We are all equally exposed to air pollution'') is the one survey item that speaks directly to this: does recognising unequal exposure (i.e.,\
disagreeing with the item) predict generosity of the disadvantaged players? (Table \ref{tab:survey-justice-dist}). We test this in two steps with Spearman rank correlations, which make no distributional assumption about the five-point response scale. First, we check whether participants' district-level measured NO$_2$ exposure predicts their agreement with the item at all, as a validity check on the belief measure itself. Second, within the disadvantaged class of each unequal treatment (24 MU in Unequal-L and 30 MU in Unequal-H, the treatment in which the model’s shortfall is largest), we test whether agreement with the item predicts that participant's own proportional contribution.

Participants in districts with higher measured NO$_2$ exposure disagree with ``we are all equally exposed'' significantly more than those in cleaner districts ($\rho = -0.106$, $p = 0.026$; Table \ref{tab:survey-justice}): the exposure inequality the endowment structure is meant to echo is, to some degree, recognised by participants themselves. This belief does not, however, predict the poorest participants' own effort ($\rho = -0.020$, $p = 0.884$, $n = 54$). The environmental-justice item is therefore a valid measure, since it tracks actual exposure, but it does not explain the excess-generosity gap the model leaves unaccounted for. This narrows what the ``persistent generosity'' explanation could be: it rules out this specific belief as a candidate mechanism without identifying an alternative one.

\begin{table*}[bp]
  \centering
  \caption{Own round-$k$ contribution regressed on peers' mean round-$(k{-}1)$
    contribution, its interaction with stated endorsement of the
    conditional-cooperation item (pr5, centred on its sample mean), initial endowment, and round; OLS with clustered standard errors (SE) on game ($n=3{,}996$; 74 games; $R^2=0.176$).}
  \label{tab:survey-cooperation}
  \begin{tabular}{lccccc}
    \toprule
    Term & Coefficient & SE & Clustered SE & $z$ & Clustered $p$\\
    \midrule
    Intercept                                  & $2.431$  & $0.152$ & $0.285$ & $8.53$  & $<0.001$\\
    Peers' mean contribution, round $k{-}1$    & $0.118$ & $0.033$ & $0.059$ & $1.99$  & $0.047$\\
    Stated conditional-cooperation             & $0.017$  & $0.066$ & $0.084$ & $0.20$  & $0.841$\\
    Peer mean $\times$ stated cooperation      & $-0.010$ & $0.027$ & $0.034$ & $-0.29$ & $0.776$\\
    Initial endowment                          & $0.019$  & $0.002$ & $0.003$ & $5.64$  & $<0.001$\\
    Round                                      & $-0.222$ & $0.011$ & $0.019$ & $-11.76$ & $<0.001$\\
    \bottomrule
  \end{tabular}
\end{table*}

\section{Early momentum, eventual success and the fairness cost of success}
\label{sm:early-momentum}

We test the hypothesis, suggested by the model-based analysis in Section~5,
that unsuccessful coalitions diverge from successful ones early in the game.
This can be examined directly on the raw experimental data by comparing the cumulative common fund after round~3. For each of
the $77$ games we recover this quantity from the round-by-round record as
\begin{equation}
  F_g \;=\; T - D_{g,3}, \qquad T = 120~\text{MU},
  \label{eq:fund-r3}
\end{equation}
where $D_{g,3}$ is the distance to target reported after round~3. We then
compare $F_g$ between the games that eventually reach the target ($n=74$) and
those that do not ($n=3$) with a game-level permutation test, described below.
Finally, among the $74$ successful games, we test whether early accumulation is
associated with inequality in the final outcome, using Spearman's rank
correlation between $F_g$ and the final Gini coefficient $G_g$. Being rank-based, this correlation is insensitive
to the skew of $F_g$ and captures monotone relationships whether or not they
are linear.

The test follows the logic of \ref{sm:perm-gini}, with three differences.
First, the grouping label is the game's eventual outcome rather than its
assigned treatment. The null hypothesis is therefore not the absence of a
treatment effect, but that $F_g$ carries no information about whether a game
will succeed: under this null, the $77$ values are exchangeable across the
success and failure labels. A significant result indicates an association
between early accumulation and eventual success, not a causal effect. Second,
the comparison pools all $77$ six-player games across the three treatments,
which share the same total endowment ($240$~MU) and target; the three failed
games are one Equal and two Unequal-H games. Third, because the failure
group contains only three games, the number of possible allocations,
$\binom{77}{3} = 73{,}150$, is small enough to enumerate in full. We therefore
compute the exact permutation distribution instead of sampling it: for every
choice of three games to label as failures, we compute the difference in means
$\Delta^* = \bar{F}^*_{\mathrm{success}} - \bar{F}^*_{\mathrm{failure}}$, and
the two-sided $p$-value is the fraction of the $73{,}150$ allocations with
$|\Delta^*| \geq |\Delta|$.
Intuitively, $p$ is the probability that three games drawn at random from the
$77$ would differ from the remaining $74$ by at least as much as the three
games that actually failed.

Games that go on to succeed have already accumulated significantly more by
round~3 than games that go on to fail: $50.6$~MU on average (SD $=6.7$, $n=74$)
versus $38.0$~MU (SD $=3.5$, $n=3$), a difference of $\Delta = +12.6$~MU. Only
$239$ of the $73{,}150$ allocations produce a difference at least this large in
absolute value, giving an exact $p = 0.0033$ (Table \ref{tab:early-momentum}). This is a genuine three-round
early-warning signal visible directly in the raw data though it rests on only
three failed games and should be read as indicative rather than a fully powered
test. Among the $74$ successful games, however, this early accumulation
carries no information about the fairness cost of eventual success: round-3 fund
and final Gini are essentially uncorrelated. Early momentum, in other words, predicts
\emph{whether} a group clears the target, not \emph{how regressive} its success
will turn out to be.

\begin{table}[tbp]
  \centering
  \caption{Distribution of responses to the environmental-justice item (item
    pr6, ``we are all equally exposed to air pollution'', 1~=~totally disagree
    to 5~=~totally agree).}
  \label{tab:survey-justice-dist}
  \begin{tabular}{lcc}
    \toprule
    Response & $n$ & \%\\
    \midrule
    1 -- Totally disagree & 40  & $9.0$\\
    2 -- Disagree          & 99  & $22.3$\\
    3 -- Neutral            & 17  & $3.8$\\
    4 -- Agree              & 100 & $22.5$\\
    5 -- Totally agree      & 188 & $42.3$\\
    \midrule
    Total & 444 & $100.0$\\
    \bottomrule
  \end{tabular}
\end{table}

\begin{table}[tbp]
  \centering
  \caption{Environmental-justice belief (pr6: ``we are all equally exposed to air pollution'', 1~=~totally disagree to 5~=~totally agree) against measured exposure and against the poorest participants' own effort. Spearman rank correlations.}
  \label{tab:survey-justice}
  \begin{tabular}{lccc}
    \toprule
    Comparison & $n$ & $\rho$ & $p$\\
    \midrule
    \shortstack[l]{District NO$_2$ exposure vs. \\ agreement with  ``we are all equally \\ exposed"} & 444 & $-0.106$ & $0.026$\\
    \shortstack[l]{Agreement with ``we are all equally \\ exposed"  vs. own proportional \\ effort (24~MU)} & 54 & $-0.020$ & $0.884$\\
    \shortstack[l]{Agreement with ``we are all equally \\ exposed" vs. own proportional \\ effort (30~MU)} & 168 & $-0.063$ & $0.418$\\
    \bottomrule
  \end{tabular}
\end{table}

\begin{table}[tbp]
  \centering
  \caption{Cumulative common fund after round~3 (of $120$~MU target), by
    eventual game outcome, across all $77$ games. The permutation test is the
    exact two-sided, game-level test described in the text.}
  \label{tab:early-momentum}
  \begin{tabular}{lccc}
    \toprule
    Eventual outcome & $n$ & Mean fund after & SD \\ 
    & & round 3 (MU) &\\
    \midrule
    Success \\ (reaches target) & 74 & $50.6$ & $6.7$ \\
    Failure \\
    (does not reach target) & 3 & $38.0$ & $3.5$ \\
    \bottomrule
  \end{tabular}

  \vspace{4pt}
  \begin{minipage}{0.92\linewidth}
    \footnotesize
    Difference $=+12.6$~MU, exact two-sided permutation
    $p = 0.0033$ ($239$ of $73{,}150$ allocations). The three failed games are one under
    Equal and two under Unequal-H; with $n=3$ in the failure group this
    result is suggestive rather than precisely estimated. Among successful
    games only, fund after round~3 vs.\ final Gini: Spearman
    $\rho = +0.033$, $p = 0.777$ ($n = 74$).
  \end{minipage}
\end{table}

\end{document}